%% file: main.tex
\documentclass[manuscript,screen,nonacm]{acmart}
\AtBeginDocument{%
  }

\setcopyright{none}
\usepackage{multirow}
\usepackage{tabularx}
\usepackage{array}
\usepackage{booktabs}
\usepackage{dblfloatfix}
\usepackage[normalem]{ulem}
\usepackage{longtable}
\usepackage{colortbl}

\providecommand{\added}[1]{#1}
\providecommand{\deleted}[1]{}

\begin{document}

\title[Shared Modular Robot Co-design by Family Members]{``Not just the things that are good for one of us'': How Modularity Can Support Shared Robot Co-design by Family Members}

\author{Lingyun Chen}
\email{lch2@iu.edu}
\orcid{0009-0007-9191-0964}
\affiliation{
  \institution{Luddy School of Informatics, Computing, and Engineering, Indiana University Bloomington}
  \city{Bloomington}
  \state{IN}
  \country{USA}
}

\author{Zhennan Yi}
\email{yizh@iu.edu}
\affiliation{
  \institution{Luddy School of Informatics, Computing, and Engineering, Indiana University Bloomington}
  \city{Bloomington}
  \state{IN}
  \country{USA}
}

\author{Kaiwen Sun}
\email{kaiwsun@iu}
\orcid{0000-0001-6568-2792}
\affiliation{
  \institution{Luddy School of Informatics, Computing, and Engineering, Indiana University Bloomington}
  \city{Bloomington}
  \state{IN}
  \country{USA}
}

\author{Selma Šabanović}
\email{selmas@iu.edu}
\orcid{0000-0002-2553-854X}
\affiliation{
  \institution{Luddy School of Informatics, Computing, and Engineering, Indiana University Bloomington}
  \city{Bloomington}
  \state{IN}
  \country{USA}
}

\renewcommand{\shortauthors}{Chen et al.}

\begin{abstract}
Domestic robots increasingly enter homes shared by multiple family members, yet a shared home does not imply shared expectations of technology. Designing one robot for a family therefore involves negotiating how different preferences can coexist within one shared robot and what makes that robot ``ours.''
We conducted modular robot co-design sessions with 11 families (N=29, ages 6–87), asking members to design robots individually, compare preferences, and collaboratively construct one shared robot. Families built negotiated sharedness by broadening some ideas to serve multiple members, allowing different preferences to coexist within the same robot, and prioritizing some needs or uses over others based on family values. Modularity supported these negotiations by enabling families to revise particular components, preserve personal differences as options, and personalize configurations for different members. We show how modularity can function as a material resource for negotiating sharedness and derive design implications for configurable shared robots.
\end{abstract}




\maketitle

\section{Introduction}
Domestic robots increasingly enter spaces that are inhabited by more than one user \cite{forlizzi2006service, sung2010domestic}. Homes are shared spaces, but family members may not experience or use them in the same way \cite{brush2007yours}; \added{the same home can support different activities, responsibilities, and social relationships} \cite{taylor2005artful}. Family members' everyday lives can shape what they expect technology to do for them \cite{strengers2019protection, davidoff2006principles, sun2026families}. Family Human-Robot Interaction (HRI) research shows that these differences extend to how household members imagine a shared robot \cite{cagiltay2020investigating, cagiltay2024toward, cagiltay2023designing}. Family members may disagree about what role the robot should play and how they want to interact with it \cite{chen2022designing, chen2025social, cagiltay2024toward}. They may also draw different boundaries around the robot's access to private information and how involved it should become in family life \cite{levinson2024our, levinson2026family}. This creates a design challenge for an embodied robot: people in the same family may want it to support them in different ways, but those preferences still have to be accommodated within one shared physical body \cite{dennler2023design,tsui2025exploring, cagiltay2024toward,levinson2024our, haripriyan2024human}. For a family, deciding what a shared robot should do can also mean deciding whose needs receive its labor, attention, and support \cite{strengers2019protection}. A robot that works well for one family member may not work equally well for another.

Modularity offers one way of structuring this challenge \cite{yim2007modular, seo2019modular, liang2025decoding} because it can allow some forms, functions, and interaction capabilities to be separable and reconfigurable \cite{yim2000polybot, chen2025sustainable, saab2019review}. Prior work has explored this flexibility across tasks \cite{seo2019modular, dai2024research, bolotnikova2025optimized}, environments \cite{hauser2020roombots, zhao2024snail}, and users \cite{kawaharazuka2023daily}, with more recent human-centered research examining modularity for personalization, adaptation, and changing needs \cite{chen2026robots}. This flexibility raises a possibility that is particularly relevant to families: varying preferences may not always need to be resolved through a single compromise \cite{civit2024robots}. Instead, diverging preferences may be accommodated through different components or configurations, allowing some aspects of the robot to be shared while others remain variable and personalized \cite{joshi2025social}. Modularity may shape not only how a robot changes over time, but also how family members arrive at and maintain agreement around a shared robot.

\added{Prior research has examined how families negotiate around shared domestic technologies, including the privacy boundaries of household robots \cite{sun2026families, levinson2024our, levinson2026family, li2026s}. HRI research has also explored how robots can provide personalized experiences for multiple users \cite{lee2012personalization, reig2020not}. While separate personal robots could accommodate individual preferences, many household activities, spaces, and caregiving responsibilities are shared. A robot intended to support the household as a whole therefore presents a distinct design challenge: accommodating different family members' needs within one embodied system \cite{brush2007yours, cagiltay2024toward}. Less is known about how different family members' preferences are negotiated into the design of one shared embodied robot.} 

Our study examines the transition from individual robot preferences to a collaboratively constructed family robot \added{focusing on how modularity reshapes the terms of negotiation: what family members need to agree on, which differences can remain, and how final their design decisions need to be}. We ask:
\begin{itemize}
 \item How do family members discuss and negotiate diverse individual preferences regarding robot design into one shared domestic robot? And how does modularity shape family discussions, negotiations, and shared decisions in the robot design process?
\end{itemize}

To answer these questions, we conducted 11 separate co-design study sessions, one with each family/household containing multiple family members, involving a total of 29 participants aged 6-87. Family members first designed their preferred robots individually, then presented and compared their ideas, discussed differences, and collaboratively created one shared robot for the whole household. 

Our findings show that family members began with different robot preferences across roles, interaction, presence, and embodiment. When designing a shared robot together, families did not average these preferences. They built ``negotiated sharedness'' by \textbf{broadening} some ideas to serve multiple family members, allowing different preferences to \textbf{coexist} within the same robot, and \textbf{prioritizing} some needs or uses over others. Modularity further provided a material resource for managing how these negotiated differences were represented. Families could \textbf{revise} particular components without reopening the robot as a whole, preserve differences as \textbf{options} that remained available, and \textbf{personalize} configurations for different family members. Some differences could be handled at the component level through parts that were revisable or differently configured, such as appearance or task-specific functions. However, differences in the robot's overall  presence or behavior in shared space could not be split this way: the same robot could not stay in the background for one family while continuously following another. These differences still required family negotiation. We also discuss our findings for designing configurable shared robots. We argue that these systems should (1) support more than one valid configuration, (2) separate what can change from what should stay stable, (3) make reconfiguration changes visible and reversible, and (4) make authority over change explicit. These lessons show how configurability can support family differences while enabling them to have one shared robot.

We make three contributions:
\begin{enumerate}
    \item \added{An empirical account of negotiated sharedness, characterizing how families give different preferences a place within one shared robot design.}

    \item \added{An account of how modularity supports sharedness without full consensus, by changing what families need to agree on and how final those decisions need to be.}

    \item \added{Family-specific design implications for configurable shared robots, addressing the interdependence of individual configuration choices and collective decisions.}
\end{enumerate}

\section{Related Work}
In this section, we review \added{four} strands of prior work (1) multi-user technologies in the home (see \autoref{lr1}), (2) family-centered HRI (see \autoref{lr2}), \added{(3) robots as shared objects (see \autoref{lr3}), }(4) modularity in robotics and design (see \autoref{lr4}). These perspectives highlight both the relational and material dimensions of shared domestic robot design, and point to the need for family-centered approaches that enable household members to jointly imagine and shape one shared robot.

\subsection{Home as a Multi-User Environment}
\label{lr1}
Homes are multi-user environments in which technologies are encountered by people with different routines \cite{koshy2021we}, responsibilities \cite{wozniak2023inhabiting}, and preferences \cite{lee2024we, apthorpe2022you, tabassum2020smart, sun2021child}. Research on domestic computing has long shown that technologies introduced into the home become embedded in existing routines and everyday household practices \cite{hughes2000patterns,tolmie2002unremarkable, crabtree2004domestic, mennicken2012hacking}. For example, \citet{chetty2007smart}'s study of networked homes showed that household technologies continually evolved through residents' ongoing efforts to configure devices, respond to breakdowns, and accommodate changing household practices. These works challenge a single-user framing of domestic technology: although a device or system may be purchased or configured by one person, its operation often affects multiple people sharing the same space.

Shared domestic technologies consequently raise questions about who can access \cite{kanchi2021multi, mazurek2010access}, configure \cite{brush2011home}, and control a system \cite{sikder2022s, huang2020amazon}, and whose preferences govern its behavior \cite{meng2021owning, davidoff2006principles}. \citet{geeng2019s}'s study of multi-user smart homes found that household members occupied different roles in adopting and managing smart devices, producing asymmetries in awareness and control over shared technologies. Related work has likewise shown that multi-user smart homes require household members to negotiate different levels of access, privacy, and oversight \cite{zeng2019understanding}. More recently, \citet{sun2026families}'s in-home study with families showed that shared smart-home technologies can become sites of interpersonal tension when parents and children hold different expectations around monitoring, autonomy, technology use, and household routines. They characterize this as an ongoing process of \textit{``tension management,''} highlighting the need for technologies that support family negotiation and compromise.

Sharing a technology therefore does not imply shared preferences, equal participation, or equal authority over how it operates \cite{geeng2019s, zeng2019understanding, zaidi2026control}. Domestic technologies are also tied to household work and care. They can change what work is delegated to technology and who remains responsible for managing it. They can also shape who benefits from that support \cite{strengers2019protection, frampton2026domestic}. For families, these relationships can also shape whose needs receive attention, whose responsibilities are delegated to technology, and whose preferences carry greater weight.

\subsection{Family-Centered HRI}
\label{lr2}
The multi-user challenges described above take on additional dimensions when the shared domestic technology is an embodied robot \cite{forlizzi2006service, sung2007my, cagiltay2022understanding, ho2023designing, ahtinen2023robocamp}. Unlike many domestic technologies that remain fixed in place or are primarily accessed through an interface, robots can move through shared spaces \cite{forlizzi2006service}, perceive and act on the environment \cite{cocsar2020enrichme}, and participate directly in everyday routines \cite{de2019robot, schneiders2021domestic}. Decisions about who can access or control the robot are tied to how work is divided, where the robot operates, and how family members coordinate with one another \cite{forlizzi2006service, sung2007my, michaelis2023off}. Early studies of the Roomba showed that robot use was shaped by relationships among people, household activities, products, and physical space \cite{forlizzi2006service}; longitudinal work further demonstrated that households developed new routines, responsibilities, and social relationships around domestic robots over time \cite{sung2010domestic}. More recent work similarly shows that households adapt routines and environments and intervene when domestic robots encounter limitations \cite{schneiders2021domestic}. Overall, these studies suggest that a domestic robot is \added{embedded} within the social and material organization of the household.

Building on this perspective, family-centered HRI shifts attention from multiple independent users toward the family as an interconnected relational system. \citet{cagiltay2020investigating} illustrate this shift through family co-design research showing that household members imagine robots differently as assistants, companions, and participants in individual or shared activities. \added{Related theoretical work examines} how family roles, relationships, routines, and broader contexts shape family-robot interactions \cite{cagiltay2023family, cagiltay2024toward}. \added{Earlier work by \citeauthor{fink2011people} also showed similarities and differences in perceptions of domestic robots within and across households \cite{fink2011people}.} Other studies similarly show that family context shapes where robots fit into everyday routines \cite{xu2024robots}, and how a robot's relational meaning may be renegotiated over time \cite{zhao2025robot}. \added{Research on domestic robot privacy has examined how family members negotiate privacy boundaries \cite{levinson2024our, levinson2026family} and collectively develop privacy design preferences for household robots \cite{li2026s}.} Less attention has been paid to how individually held preferences are negotiated among family members and materially translated into the form and configuration of one shared embodied robot. We focus on the transition from individual robot design to a collaboratively constructed family robot, examining how family members negotiate their different preferences and how modularity supports the representation of those differences within one shared design.

\subsection{Robots as Shared Objects}
\label{lr3}

\added{Robots, as a form of digital technologies, when they are used in the family setting taking up spaces of the home environment, they are also considered as objects and artifacts \cite{forlizzi2006service, sung2010domestic}. Prior work across fields also has described how people come to share an artifact without sharing a common understanding of it. Sociological work on \textit{negotiated order} by Strauss ~\cite{strauss1978negotiations} treats shared arrangements as a continuous production among people to revise through negotiation, in the forms of unspoken agreements, trade-offs, compromises, alliances, and even passive resistance. This ongoing production requires people to constantly interpret, bend, reinforce, or renegotiate them to get things done ~\cite{strauss1978negotiations}. In science and technology studies, Star and Griesemer~\cite{star2025institutional} introduced the concept \textit{boundary objects} to show how objects, from concrete digital technologies to abstract ideas, can still coordinate groups who interpret it differently, being stable enough to be shared yet flexible enough to hold distinct local meanings. From a design perspective, \textit{Value Sensitive Design} frames design as a site where tensions among stakeholders' values are surfaced and worked through~\cite{friedman2026value, miller2007value}, and \textit{ participatory design} argues that productive design need not end in consensus~\cite{bjorgvinsson2012agonistic}. }

\added{Our study concerns a modular robot shared by family members, including parents and children, who may hold different perspectives on the rules governing shared technology~\cite{hiniker2016not, sun2026families}. Together, these perspectives suggest that designing for a piece of technology for shared use among people would involve ongoing negotiation over meanings, values, and boundaries. In our study, when each family designs a robot together, we anticipate that these negotiations might be reflected through the choices of the form and configuration of one embodied artifact.}

\subsection{Modularity in Robotics and Design}
\label{lr4}
Modularity offers a way for different household needs to coexist within one shared robot through reconfigurable forms and capabilities \cite{ethiraj2004modularity, moubarak2012modular, sproewitz2009roombots}. In robotics, modularity has traditionally referred to systems composed of interchangeable units that can be assembled or reconfigured to produce different structures, capabilities, or modes \cite{yim2007modular, brunete2017current, saab2019review, yim2000polybot}. For example, self-reconfigurable systems can reorganize their physical structure to support different forms of movement or manipulation \cite{yim2007modular}, while Roombots have explored reconfigurable robotic modules as adaptive furniture that can assume different spatial and functional configurations \cite{sprowitz2010roombots, sproewitz2009roombots}. Across these studies, modularity primarily provides technical flexibility by allowing a robotic system to change what it can physically become or do.

More recent HRI and design research has begun to examine modularity from a more human-centered perspective \cite{colle2025co, chen2026robots, antony2026introducing}. For example, \citet{colle2025co} developed a modular co-design approach in care settings that translated the needs of care recipients and caregivers into reconfigurable functional modules. Chen et al. framed modularity as an approach to support personalization, adaptability, sustainability, and longer lifespans through components that can be reconfigured, replaced, or reused \cite{chen2026robots, chen2025sustainable}. Similarly, systems such as Katakko have explored modular embodiment as a way for users to construct personalized social agents with different physical forms \cite{yokoi2026katakko}. These studies shift modularity from an engineering property alone toward a design resource through which robot embodiment can remain open to user interpretation, change, and potentially negotiation among multiple users. \added{Beyond modular robotics, HRI research has explored personalization through adaptive interactions and services \cite{lee2012personalization}, as well as multi-person personalization through flexible agent embodiment, including re-embodiment and co-embodiment \cite{reig2020not}.}

\added{While prior work has explored modularity and personalization across different tasks and users, less is known about how modularity serves as a resource for negotiating} \textit{simultaneous differences among multiple users} of the same robot. In a family setting, the design problem is not only how a robot should change as needs evolve, but also whose preferences should be represented when different needs coexist, which features should be shared or made configurable, and what should remain stable across family members. We address this gap by examining how families use modular robot components to compare, prioritize, combine, reconfigure, or leave unresolved their individual preferences when constructing one shared domestic robot.

\section{Study Design}
We conducted separate in-person co-design study sessions with each of the 11 families to examine how family members individually imagine a domestic robot and how they subsequently negotiate those preferences when creating one shared robot together. This helped us to treat the family as the primary relational context of the study and examine within-family similarities, differences, and decision-making processes. We adopted a co-design approach to engage family members as active contributors in articulating and materializing their own ideas about future domestic robots \cite{sanders2008cocreation, chen2026robots, bai2026towards}. Co-design commonly uses tangible and generative materials to help non-designers externalize ideas and participate in design activities without requiring formal design expertise \cite{hofstede2024human, chen20253r}. This approach was also informed by Chen et al.'s modular co-design study \cite{chen2026robots}, which used interchangeable robot components as generative resources for imagining different robot configurations. Structured design tools have similarly been used in social robot co-design to make complex design considerations more accessible and discussable among participants. 

Each family participated in one session lasting approximately 90 minutes. Sessions were conducted either in participating families' homes or in a university lab, depending on participants' preferences and availability. The study was designed around an individual-to-collaboration progression. Family members first independently designed their preferred robots using the provided modular design materials, then compared and discussed their designs, and finally constructed one shared modular robot as a family. This structure allowed us to examine not only the resulting robot concepts, but also how individual ideas were retained, modified, combined, or left out during collaborative design.

To support this process, we developed a modular robot co-design toolkit (see \autoref{fig:collection_modules}) consisting of illustrated stickers showing various robot components, drawing materials, and blank paper that participants could select, combine, reinterpret, annotate, modify, or extend. We describe the design of the toolkit in more detail below.

\subsection{Participants and Recruitment}

We recruited 11 families (29 participants, 2–4 members per family) in the United States, representing diverse household compositions. We use family to refer to people who self-identified as belonging to the same family and participated in the session as a family unit. \added{F1, F2 included family members who lived separately for much of the time but still spent periods of time together, while others included members who lived together more consistently. Regardless of living arrangements, participants envisioned a shared robot for a domestic space they used together.} Participating families included couples (F2, F3, and F10), siblings (F1 and F5), parent–child families (F7, F8, F9, and F11), a multigenerational family (F4), and a mother-in-law–daughter-in-law dyad (F6). Two households (F2 and F11) were cross-cultural families. Participants ranged in age from 6 to 87. Table \ref{tab:participant_demographics} provides an overview of participating families and participants.

Participation in the individual design activity was limited to children aged six and older because it required participants to independently select, arrange, and explain their design choices. Younger children could be present but were not enrolled as participants or treated as separate units of analysis. This included a 5-month-old infant in F6, a 3-year-old child in F9, and a 4-year-old child in F11 who informally helped color P28$_{\text{40/M}}$'s collage. Family members could nevertheless consider these children's anticipated needs when designing the shared robot, so their perspectives appeared only indirectly through other family members' accounts and design decisions.

We recruited through multiple channels, including community organizations, university mailing lists, social media, personal networks, word of mouth, and flyers distributed at local libraries, food banks, churches, and public events. We did not require previous experience with robotics, co-design, or visual design. Prior robot experience was categorized as no prior experience, limited experience (e.g., brief interaction with a toy or social robot), or everyday use (e.g., routine use of a robot vacuum).

\begin{table*}[t]
\caption{Participant demographics and prior experience with robots.}
\label{tab:participant-demographics}
\centering
\small

\renewcommand{\arraystretch}{1.15}
\setlength{\tabcolsep}{5pt}

\begin{tabularx}{\textwidth}{
@{}
>{\raggedright\arraybackslash}p{0.065\textwidth}
>{\raggedright\arraybackslash}p{0.18\textwidth}
>{\raggedright\arraybackslash}p{0.10\textwidth}
>{\centering\arraybackslash}p{0.065\textwidth}
>{\centering\arraybackslash}p{0.05\textwidth}
>{\raggedright\arraybackslash}p{0.22\textwidth}
>{\raggedright\arraybackslash}X
@{}
}

\toprule
\textbf{Family ID}
& \textbf{Family Composition}
& \textbf{Participant ID}
& \textbf{Gender}
& \textbf{Age}
& \textbf{Education}
& \textbf{Prior Robot Experience} \\
\midrule

\multirow[t]{3}{=}{F1}
& \multirow[t]{3}{=}{Siblings}
& P1 & M & 22 & Bachelor's & Used in everyday life \\

& & P2 & F & 20 & Undergraduate student & Limited experience \\

& & P3 & F & 19 & Undergraduate student & Limited experience \\

\midrule

\multirow[t]{2}{=}{F2}
& \multirow[t]{2}{=}{Couple}
& P4 & M & 42 & Ph.D. & Used in everyday life \\

& & P5 & F & 37 & Ph.D. & Used in everyday life \\

\midrule

\multirow[t]{2}{=}{F3}
& \multirow[t]{2}{=}{Couple}
& P6 & F & 33 & Ph.D. student & Limited experience \\

& & P7 & F & 37 & Ph.D. & Limited experience \\

\midrule

\multirow[t]{4}{=}{F4}
& \multirow[t]{4}{=}{Multigenerational family}
& P8 & M & 16 & High school student & Never used \\

& & P9 & M & 57 & Bachelor's & Limited experience \\

& & P10 & F & 86 & Bachelor's & Limited experience \\

& & P11 & M & 87 & Bachelor's & Limited experience \\

\midrule

\multirow[t]{2}{=}{F5}
& \multirow[t]{2}{=}{Siblings}
& P12 & F & 18 & High school & Limited experience \\

& & P13 & F & 9 & Elementary school student  & Limited experience \\

\midrule

\multirow[t]{2}{=}{F6}
& \multirow[t]{2}{=}{Mother-in-law and daughter-in-law}
& P14 & F & 61 & Bachelor's & Limited experience \\

& & P15 & F & 35 & Ph.D. student & Used in everyday life \\

\midrule

\multirow[t]{3}{=}{F7}
& \multirow[t]{3}{=}{Parents and one child}
& P16 & M & 9 & Elementary school student  & Never used \\

& & P17 & M & 40 & Bachelor's & Limited experience \\

& & P18 & F & 38 & Bachelor's & Limited experience \\

\midrule

\multirow[t]{2}{=}{F8}
& \multirow[t]{2}{=}{Mother and daughter}
& P19 & F & 9 & Elementary school student  & Limited experience \\

& & P20 & F & 39 & Bachelor's & Never used \\

\midrule

\multirow[t]{4}{=}{F9}
& \multirow[t]{4}{=}{Parents and children}
& P21 & F & 6 & Kindergarten student & Never used \\

& & P22 & M & 7 & Elementary school student & Never used \\

& & P23 & F & 33 & Bachelor's & Limited experience \\

& & P24 & M & 32 & Bachelor's & Limited experience \\

\midrule

\multirow[t]{2}{=}{F10}
& \multirow[t]{2}{=}{Couple}
& P25 & M & 30 & High school graduate& Limited experience \\

& & P26 & F & 50 & High school graduate& Limited experience \\

\midrule

\multirow[t]{3}{=}{F11}
& \multirow[t]{3}{=}{Parents and two children}
& P27 & M & 9 & Elementary school student  & Never used \\

& & P28 & M & 40 & Ph.D. & Limited experience \\

& & P29 & F & 38 &  Ph.D.  & Limited experience \\

\bottomrule
\end{tabularx}

\label{tab:participant_demographics}
\end{table*}

\subsection{Co-Design Materials}

\begin{figure}
    \centering
    \includegraphics[width=1\linewidth]{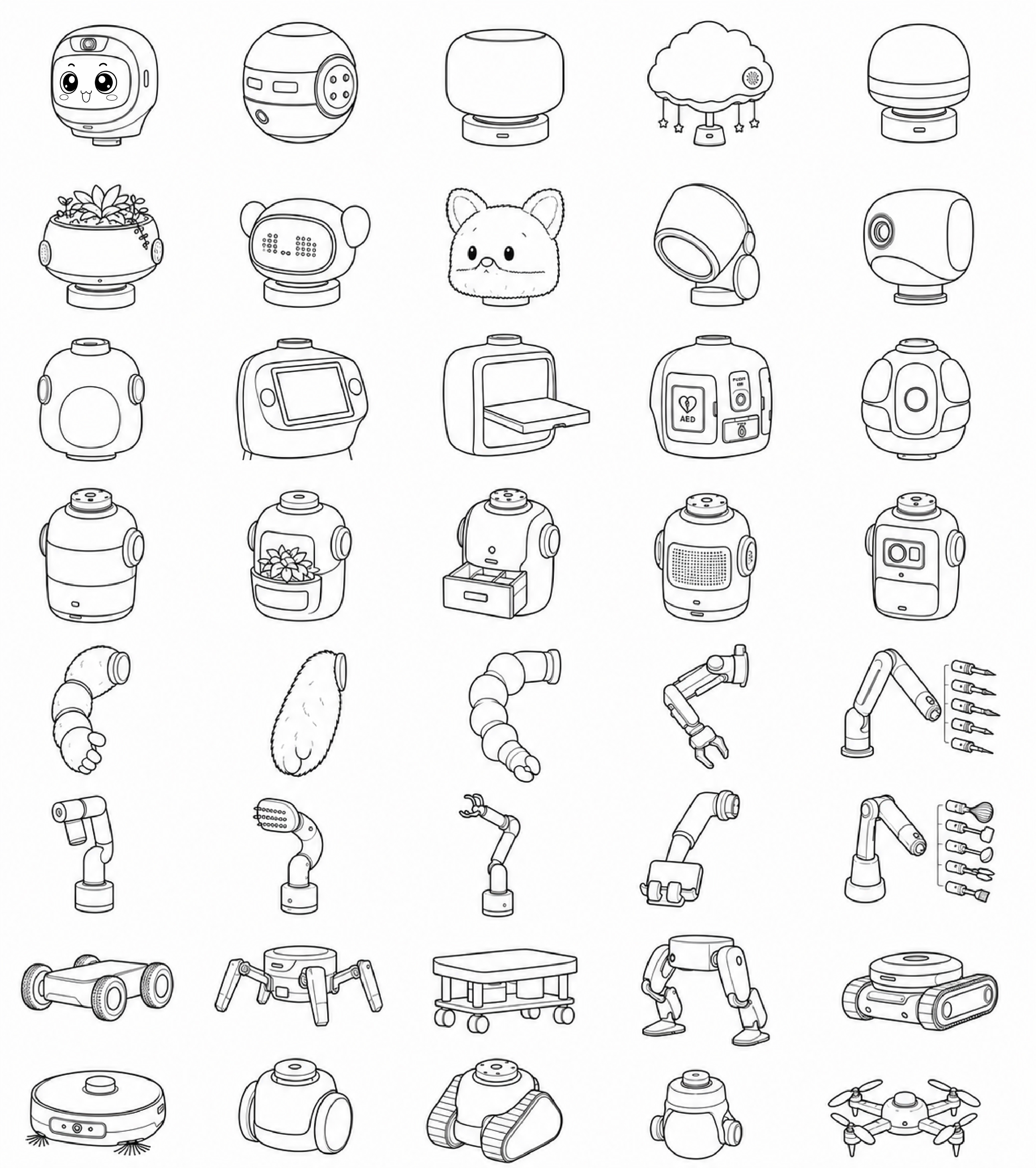}
    \caption{Modular robot components provided in the co-design toolkit. The black-and-white stickers depict a range of possible robot forms and capabilities, including expressive, functional, manipulative, and mobility-oriented components. Participants could freely select, combine, reinterpret, modify, or extend these components when creating their robot designs.}
    \Description{A grid of black-and-white line drawings showing modular robot components used in the family co-design workshops. The collection includes varied robot head and body forms, screens, speakers, plant holders, storage and medical components, soft and mechanical arms, grippers and tool attachments, and mobility options such as wheels, legs, tracks, cleaning bases, and a drone. The components use a consistent line-drawing style and are presented separately so participants can combine and reinterpret them when designing robots.}
    \label{fig:collection_modules}
\end{figure}

We offered participants the co-design toolkit (see \autoref{fig:collection_modules}) to provide scaffolding for participants' imagination rather than to present a predefined design space. Our goal was to provide a set of concrete starting points from which they could design, compare, and develop their own ideas.

The toolkit consisted of 40 illustrated modular robot-part stickers, pens and markers, and blank paper for drawing and customization. The modular stickers represented a deliberately diverse set of possible forms and capabilities, including components that visually suggested expressive interfaces, soft or tactile forms, screens and storage, manipulators, and different forms of mobility without prescribing a single humanoid form or organizing it around a fixed set of robot functions. This breadth was intended to make multiple robot forms immediately available for exploration while avoiding orientation toward one conventional robot morphology. 

We also kept the illustrations black and white so that participants could add their own colors and visual details. At the same time, the illustrations were designed to provide recognizable visual cues without prescribing what each component had to do. We therefore did not provide participants with predefined names or functional descriptions for individual modules. Instead, participants were asked to interpret the visual features themselves, imagine what functions or interactions they could support, and explain the reasoning behind those interpretations. We also did not organize or label these components according to predefined anatomical categories such as heads, arms, upper bodies, or lower bodies. Although some components visually resembled familiar robot parts, they were presented together as flexible design resources. This less prescriptive organization was intended to avoid implying that robots should follow a predefined bodily structure. A familiar-looking component could therefore be used conventionally, assigned a different function, repositioned, or treated as inspiration for a participant-created part.

Participants were explicitly told that the supplied components were examples. They could use any, all, or none of them; reinterpret their intended functions; combine them in unconventional ways; draw on, color, annotate, or otherwise modify them; or create entirely new components and robot forms using the blank materials provided. The toolkit offered visual starting points while preserving room for ideas beyond the forms represented by the research team. \added{Participants exercised this flexibility in different ways. For example, F2 produced an entirely hand-drawn collaborative design, explaining that the available components were insufficient to fully express their needs. Some families extended the provided components through additional drawings, annotations, or new functional interpretations. Through these adaptations, participants expanded the toolkit's initial visual vocabulary. They developed robot forms and functions that reflected their own ideas and needs.}%

At the beginning of the session, we also showed two example modular robot configurations to demonstrate how the materials could be combined and customized. The examples illustrated only that components could be rearranged, customized, and assigned different functions; they were not presented as target robot designs.

\subsection{Study Set-up}
Each session consisted of five parts: (1) warm-up and orientation, (2) individual design, (3) sharing and negotiation, (4) collaborative design, and (5) reflection and discussion. Throughout the activities, the facilitator primarily used open-ended prompts to encourage participants to explain their design choices, compare different perspectives, and discuss emerging differences. 

\subsubsection{Warm-up and Orientation}
We began with a brief conversation about household routines, frequently used spaces, prior experiences with robots, and participants' expectations for a domestic robot. We emphasized that there were no correct robot designs and that drawing ability was not important. Participants were also invited to discuss considerations such as functionality, appearance, comfort, privacy, or other priorities relevant to their family.

The facilitator then introduced the modular robot components and explained that different parts could change both what a robot looked like and what it could do. Participants were not told what any individual module was intended to represent or accomplish; instead, they were encouraged to interpret the modules and assign their own functions based on the visual forms. We showed participants two example robot configurations to demonstrate how modules could be combined, assigned different functions, and customized with additional features. The examples were presented to illustrate how the toolkit could be used. When available, we also collected a photograph of the selected home location as contextual reference material. \added{These questions helped participants situate their robot designs in their family routines and living environments, instead of serving as independent variables in the analysis.}

\subsubsection{Individual Design}
Each family member first created an individual speculative modular robot without consulting the other participants. Using the same set of 40 module stickers, participants were asked to imagine a robot that would fit their family context and the selected home location. They could select and arrange modules, annotate their functions, draw additional components, and customize the robot with colors, textures, or other features.

To encourage participants to articulate their own priorities while keeping the designs manageable, each individual design included between 2 and 8 primary modules. \added{This guideline was introduced before the design activities to provide a manageable design space for comparing individual preferences so that they could contrast and discuss their preferences. No individual participant exceeded this limit or was asked to remove components.} During this process, the facilitator also asked participants to explain what each selected component represented and why particular modules or functions were important to them. This phase established a baseline of each family member's initial robot preferences before explicit family negotiation, allowing us to trace how those preferences were later retained, modified, combined, prioritized, or omitted during collaborative design.

\subsubsection{Sharing and Negotiation}
After completing their individual designs, family members presented their robots one at a time. They explained its intended role and functions, why they chose particular modules, and which features were most important to them. This made individual preferences and priorities visible to the rest of the family before collaborative design began.

The family then compared their individual robots, discussed similarities and differences across designs, and identified features or functions that were compatible or in tension. We prompted participants to discuss potential trade-offs and decide which ideas or modules they wanted to retain, modify, combine, or omit. When preferences competed, we also asked participants to explain why a particular idea should be retained or prioritized, including considerations such as broader household usefulness, individual need, privacy, or safety. This phase primarily made individual differences explicit and captured how family members discussed, justified, and negotiated those differences before constructing one shared robot.

\subsubsection{Collaborative Design}
Following this discussion, family members jointly created one shared modular robot for use by the whole family. They could reuse modules from their individual robots, modify or combine existing ideas, remove features, or introduce new modules that emerged through discussion. As in the individual activity, the shared robot was also limited to 2–8 primary modules. \added{F1 reached the eight-module limit without exceeding it during the collaborative discussion. F9 considered more than 8 modules during collaborative design.} 

After completing the shared robot, participants described its functions, the family needs it was intended to address, and why particular modules were included. We also asked how they decided what to retain or leave out, how the resulting configuration addressed different family members' needs, and whether some family members' priorities were more strongly represented in the final robot than others. With the preceding negotiation phase, this activity allowed us to compare individual and shared artifacts and trace how preferences were retained, combined, modified, prioritized, or omitted.

\subsubsection{Reflection and discussion}
We concluded with a semi-structured group reflection on the transition from individual to collaborative design and on participants' experiences with modularity. Families discussed what had been easiest or most difficult to agree on, where disagreements or compromises emerged, how the shared robot might affect family life, and what they found helpful or limiting about designing with modular components. These reflections supplemented the observable design process by capturing participants' own interpretations of negotiation and configurability.

\subsection{Data Collection and Analysis}
All sessions were audio-recorded with participant consent and transcribed for analysis. Recorded sessions ranged from 70 minutes to 110 minutes. Our dataset included study transcripts, individual and shared robot artifacts, participant annotations, and researcher field notes. Completed artifacts were digitized after each session. We analyzed these annotations alongside participants' verbal explanations to understand visual features through the meanings participants assigned to them. 

We adopted an interpretive qualitative approach \cite{adams2008qualititative,boehner2007hci} and conducted thematic analysis \cite{clarke2014thematic,braun2006using} across the multimodal dataset. We organized the data by family, pairing each participant's individual artifact with their corresponding transcript segments and the family's final shared design. \added{The first author conducted the coding and primary analysis of all 11 family sessions. The second author read the session transcripts and discussed codes and interpretations with the first author on an ongoing basis as the codes were being developed. After the first round of coding was completed, the second author reviewed the codes against the transcripts and design artifacts, and the two authors discussed differences in interpretation. The research team met regularly to discuss codes, memos, and candidate themes; differences in interpretation were discussed until agreement was reached. } Initial open coding focused on three interconnected aspects of the design process. First, we coded participants' individual robot designs, including intended roles and beneficiaries, embodiment, interaction, privacy, and underlying design priorities. Second, we coded family negotiation around the shared design, including proposing and justifying ideas, agreement and disagreement, negotiating trade-offs, prioritizing preferences, and reaching or leaving decisions unresolved. We also attended to the underlying priorities participants used to explain why particular ideas should be retained, generalized to serve more family members, made optional, or prioritized over others. Third, we compared individual and shared artifacts to trace how ideas and modules changed through collaboration, examining whether they were retained, modified, combined, made optional, omitted, replaced, or newly introduced. \added{To trace these changes at the family level, we followed individual design ideas across three stages: their initial articulation, how they were discussed or negotiated during collaboration, and how they were represented in the final shared robot.}

We iteratively compared codes within and across families to identify recurring patterns as well as cases that challenged emerging interpretations. \added{Through this process, we developed two sets of themes: how families negotiated differences through broadening, coexistence, and prioritization, and how modularity shaped decisions through revision, retaining options, and personalization.} Themes were refined through repeated comparison across transcripts and artifacts, with analytic decisions documented through memos and research-team discussions. \added{We reviewed all 11 families to examine the occurrence and overlap of the identified themes. Multiple themes could occur within the same family. Definitions, coding criteria, and representative examples are provided in the codebook (Appendix~\ref{app:codebook}).}

\subsection{Ethics}
The study was reviewed and approved by the University Institutional Review Board (IRB). Before each session, adult participants provided informed consent. When children participated, parental permission and child assent were obtained before beginning the study. Participants were reminded that participation was voluntary, that they could decline any activity or question, take a break, or stop participating at any time without penalty. Before audio recording began, the facilitator confirmed participants' permission to record. To protect participants' privacy, all identifying information was removed from the dataset. Audio recordings were transcribed and anonymized, and design artifacts were labeled only with participant codes (e.g., P1–P29). Data were stored securely and used solely for research purposes. In reporting our findings, we use pseudonyms or participant identifiers to ensure confidentiality. Families were compensated 30 dollars for their participation.

\section{Findings}
Across our families, designing one shared robot did not mean starting from or arriving at one common idea of what the robot should be. Family members often began with different expectations for the robot, and these differences did not disappear during collaborative design. Instead, families made one robot shared by deciding which ideas could serve more household members, which different preferences could remain together, and which needs should carry greater weight. Modularity further changed what families had to settle into one fixed design by allowing some decisions to remain revisable, interchangeable, or specific to different family members. We first examine how families moved from individual robot design to one shared family robot (Section~\ref{sec:shared}), and then how modularity shaped which differences could remain open or configurable within that shared robot design (Section~\ref{sec:modularity}).

\subsection{From ``Mine'' to ``Ours'': Building Negotiated Sharedness}
\label{sec:shared}
\added{After comparing their individual designs, families negotiated which preferences to retain in one shared robot. }They moved from ``mine'' to ``ours'' in three recurring ways: (1) broadening, where an individual idea became relevant to more household members; (2) coexistence, where different preferences remained represented together; and (3) prioritization, where some needs or preferences were given greater weight. \added{These forms of negotiation were not mutually exclusive. A family could broaden the relevance of one preference, retain other preferences alongside it, and give particular needs greater weight within the same shared design.}

\subsubsection{The ``Mine'': Different Robot Designs Within One Family}
\label{sec:mine}
\begin{figure}
    \centering
    \includegraphics[width=1\linewidth]{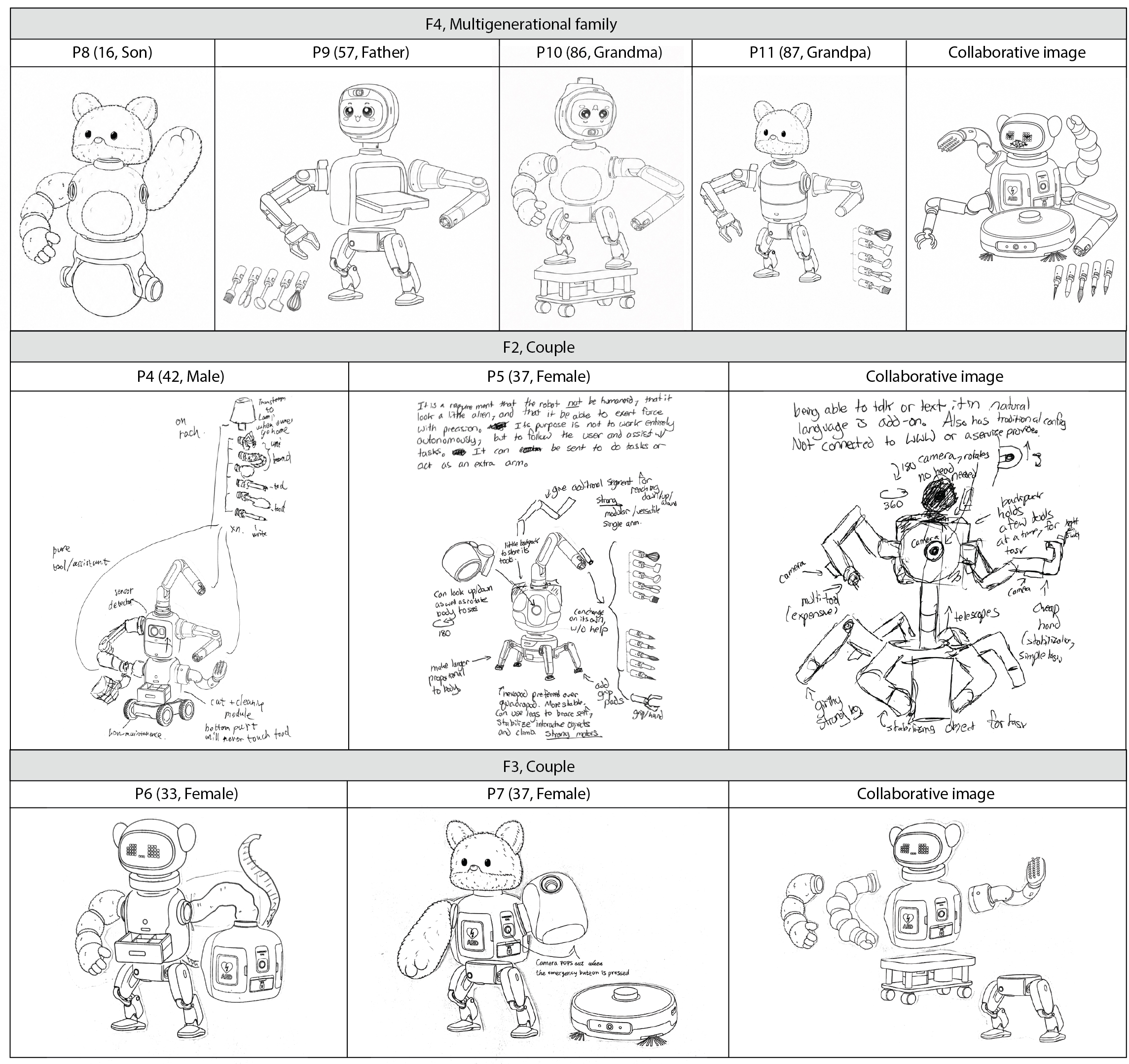}
    \caption{Individual and collaborative robot designs from F4, F2, and F3, illustrating how family members began with different expectations around robot embodiment, presence, functions, and interaction before negotiating one shared design.}
    \Description{Comparison of the individual robot collages and the collaborative family robot for families F4, F2, and F3. The designs show different choices of robot form and modules before and after family negotiation.}
    \label{fig:1}
\end{figure}

The individual designs first revealed that members of the same family could imagine different domestic robots across \textbf{embodiment, functions, presence, interactions}. 

The multigenerational F4 showed how differences in \textbf{embodiment and function} could reflect different orientations of support (see \autoref{fig:1}). P8$_{\text{16/M}}$ designed a robot primarily around emotional support: \textit{``Its body and arms are all very furry. Its main purpose is to provide emotional comfort. When needed, it could also give you a massage.''} His collage reflected this role through an animal-like head, large furry arms, and a rounded body. By contrast, P11$_{\text{87/M}}$, his grandpa, imagined a domestic worker:\textit{``work. Do chores—sweep the floor, cook, things like that.''}  However, P10$_{\text{86/F}}$ imagined: \textit{``a robot can take children outside to play. It can be like a little companion that takes children out to play.'' }The contrast was between different ideas of where robotic care should be directed within the family. Their designs therefore differed in what the robot should do, and in whom its support was imagined to benefit.

Differences also appeared in how much \textbf{presence} the robot should have in everyday life. In F2 (see \autoref{fig:1}), P4$_{\text{42/M}}$ preferred \textit{``minimal interaction''} and imagined a robot that would remain in the background when people were home, stopping its work and covering its camera for privacy. By contrast, P5$_{\text{37/F}}$ imagined a robot that would \textit{``literally just follow me around all day, and then when I'm working, it would just dock next to me in its battery thing so that it could recharge.''} Robot presence was therefore not a neutral design choice, but reflected different expectations about how much access a shared robot should have to everyday family life.

F3 differed around social meaning of \textbf{interaction} (see \autoref{fig:1}). P6$_{\text{33/F}}$ preferred mediated commands: \textit{``I want it to be a tool. I do not want to communicate with it directly or have human-like emotional communication with it.''} She explained: \textit{``Once you speak to it, there is inevitably something emotional about the interaction.''} In contrast, P7$_{\text{37/F}}$ saw voice as a practical form of access, asking:\textit{ ``what if someone cannot conveniently use their hands?''}. Their difference was therefore not only phone input versus voice input. The same interaction mode could mean unwanted social closeness to one family member and accessible control to another.

Across these cases, family differences were not limited to preferred modules or features. Family members attached different purposes, relationships, and meanings to the robot's embodiment, functions, presence, and interaction. The individual designs therefore surfaced not only different preferences, but different claims about how the robot's attention, labor, and support should be distributed within the family. This distributional issue became central once family members had to move from their individual designs to one shared robot, because collaborative design required them to decide whose needs should be represented, how, and to what extent.

\subsubsection{Broadening the Design: Finding Common Ground}
\label{sec:broadening}
\begin{figure}
    \centering
    \includegraphics[width=1\linewidth]{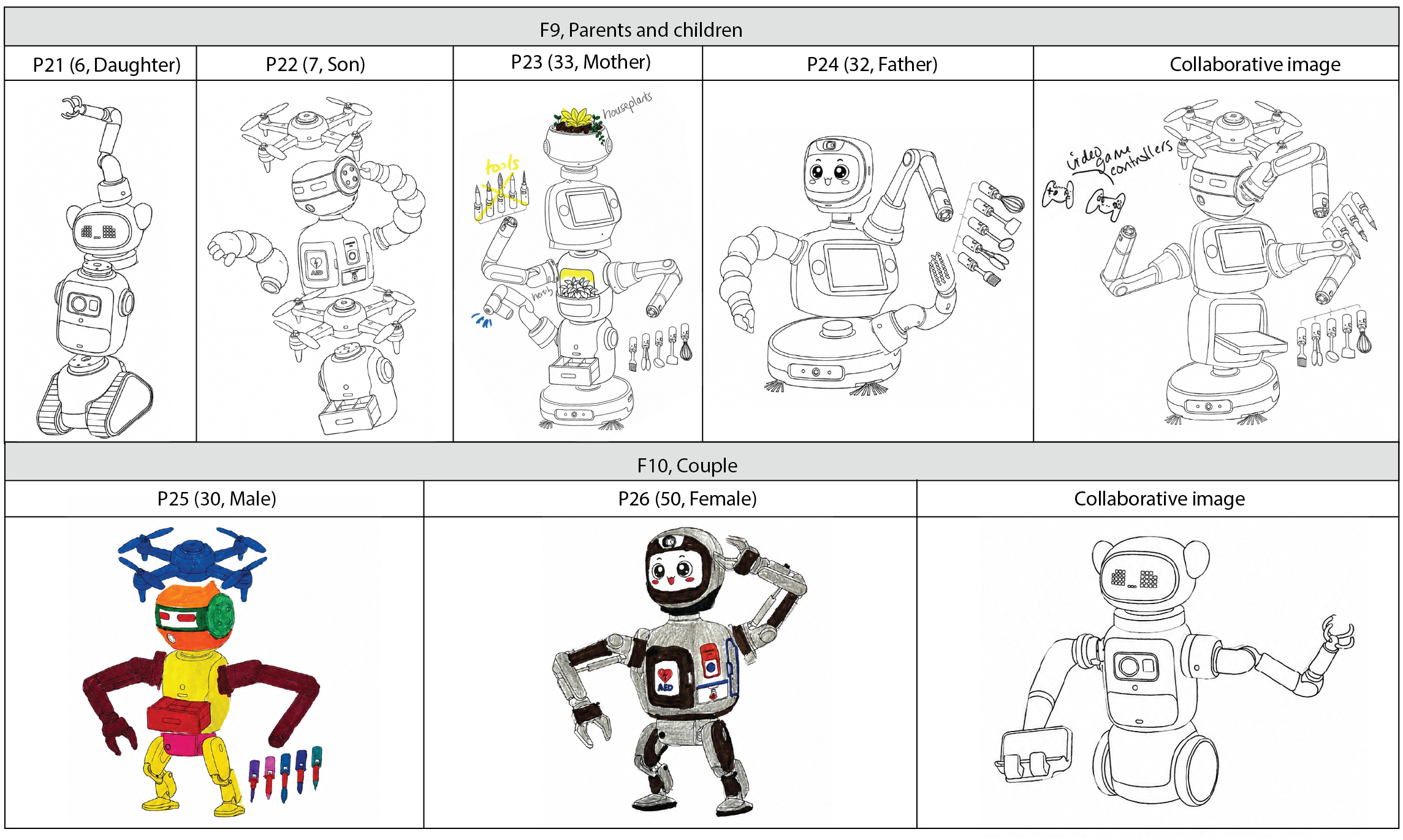}
    \caption{Individual and collaborative robot designs from F9 and F10, illustrating how families broadened individual ideas into features and capabilities with relevance across multiple family members and uses.}
    \Description{Comparison of individual robot collages with collaborative designs for F9 and F10, showing which modules were retained or combined in one robot for each family.}
    \label{fig:2}
\end{figure}

The first \added{way families moved from individual designs to a shared robot was broadening: they made individual ideas shareable by expanding who or what those ideas could serve. An initially individual preference was extended or reframed to become relevant to additional family members.} Broadening did not require family members to agree on why a feature was valuable. Instead, common ground could form around a capability that supported different people for different reasons. What became shared was not necessarily the meaning of a feature, but its relevance across the household.

F9 showed broadening through a \textbf{shared capacity} \added{:one component that could serve several family members' different uses at once}(see \autoref{fig:2}). The four individual collages began with visibly different individual robots, including ideas centered on expression, entertainment, mobility, cooking, and household work. During collaborative design, family members considered whether one feature could support several different uses. The screen was among the easiest components to keep because, as P23$_{\text{33/F}}$ explained, \textit{``the screen we could all use''}: children could use it for games or television, while adults could use it for recipes. P24$_{\text{32/M}}$ summarized that they \textit{``had to consider everybody's needs and not just the things that are good for one of us.''} The screen supported several uses at once. Common ground emerged at the level of a shared capacity: family members could agree that the screen belonged in the robot while continuing to value it for different reasons.

F10 showed broadening through \textbf{generalization} by moving away from functions that were strongly tied to one person (see \autoref{fig:2}). P25$_{\text{30/M}}$ designed a work-specific robot for his remodeling job, including a drone for photographing houses, arms for passing tools and painting, and storage for work equipment. P26$_{\text{50/F}}$ imagined support-specific robot around health, emergencies, and everyday assistance. Their shared collage moved away from both highly specific individual concepts. It combined a camera and display for obtaining information, a hand for passing objects and charging a phone, and a wheeled base into a more general-purpose configuration. As P26$_{\text{50/F}}$ explained:\textit{``this robot can help anybody,''} suggesting a shift away from functions tied to one person's particular activities toward capabilities with broader household relevance.

Across these families, broadening changed the unit around which agreement formed. Families did not always agree on a particular use or on the original reason for wanting a feature. Instead, they found common ground by moving from one person's use toward capabilities that could support several people or situations. Sharedness emerged by extending the relevance of individual preferences. Agreement therefore shifted from shared reasons to shared usefulness.

\subsubsection{Coexistence: Keeping Different Preferences}
\label{sec:coexistence}
\begin{figure}
    \centering
    \includegraphics[width=1\linewidth]{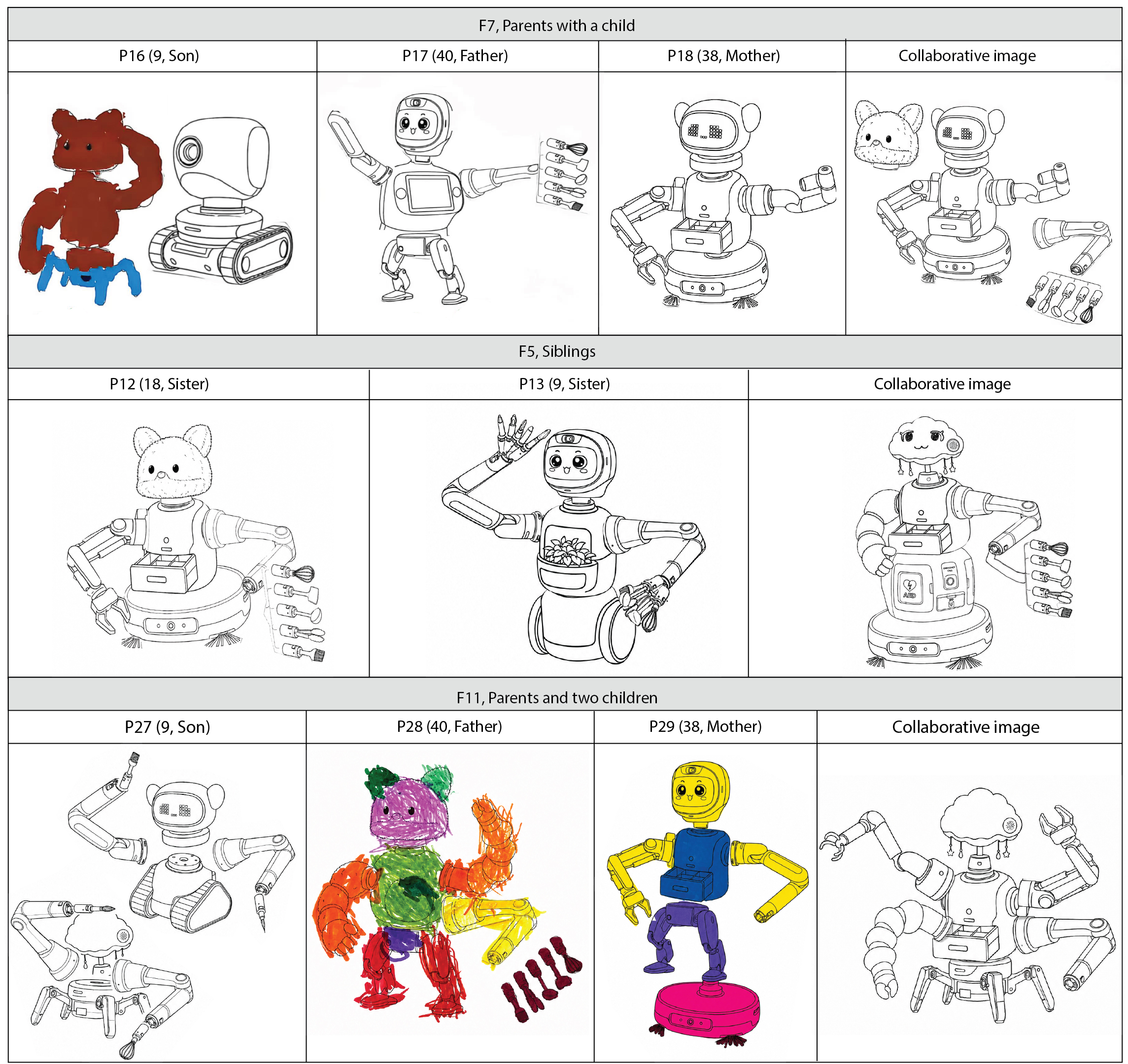}
    \caption{Individual and collaborative robot designs from F7, F5, and F11, illustrating how differently motivated purposes, design priorities, and individually valued uses remained represented within one shared robot.}
    \Description{Comparison of individual and collaborative robot collages for F7, F5, and F11, showing different preferences represented together in the shared designs.}
    \label{fig:3}
\end{figure}

The second \added{way }was coexistence: \added{families kept different individual preferences side by side in the shared robot instead of turning them into one common preference. Distinct preferences remained individually identifiable within the same shared robot.}

F7 began with robots organized around different \textbf{purposes} (see \autoref{fig:3}). P17$_{\text{40/M}}$ designed a cooking robot, while P18$_{\text{38/F}}$ focused on storage, cleaning, and returning household items to their designated places. The child's design emphasized a more playful robot. During collaborative design, P17$_{\text{40/M}}$ explicitly asked their son, \textit{``Keep mom's design? But we also need to include yours, so what should we do?''} \added{The father thus encouraged his son to contribute to the shared decision instead of deciding which preferences to retain on his behalf. }The family retained elements for household chores, added a cooking arm, and kept features for the child's companionship and entertainment. They later described the robot as supporting \textit{``several aspects of family life.''} These purposes remained distinct within the final robot. 

F5 showed coexistence at the level of particular \textbf{design} features: different priorities remained visible in different aspects of the same robot (see \autoref{fig:3}). Both siblings preferred a cute and friendly appearance. P12$_{\text{18/F}}$ emphasized practicality and initially imagined the robot staying in a fixed place such as the kitchen, while using an animal-like head to soften what she described as an otherwise mechanical body: \textit{``adding an animal-like head balances that out a little.''} P13$_{\text{9/F}}$ wanted a robot that would \textit{``follow me around''} and favored a more expressive head because ``The body underneath looks a little stiff.'' Their collaborative robot retained a highly functional body while adopting a softer, expressive cloud-like head and a mobile interaction style in which family members could call the robot over when needed. The shared design therefore preserved both practical and socially expressive qualities instead of forcing the robot into either a purely functional or purely companion-like role.

F11 extended coexistence to an \textbf{individually valued use} (see \autoref{fig:3}). P27$_{\text{9/M}}$ imagined a bedtime robot that could help him relax and fall asleep, while the parents emphasized practical functions such as vacuuming, storage, and laundry. Their collaborative robot retained the son's sleep-related module alongside these household functions. \added{A personally valued use could thus remain part of the shared robot without defining its overall purpose.}

\added{In F7 and F11, children's preferences for companionship or sleep-related support remained alongside adults' household functions, while F5 combined practical and socially expressive qualities. Across these cases, families could agree on one shared robot without converging on a single understanding of what that robot should be for. Coexistence therefore allowed sharedness to emerge through the accommodation of different purposes, rather than their resolution into one common preference.}

\subsubsection{Prioritization: Shared Does Not Mean Equal}
\label{sec:prioritization}
\begin{figure}
    \centering
    \includegraphics[width=1\linewidth]{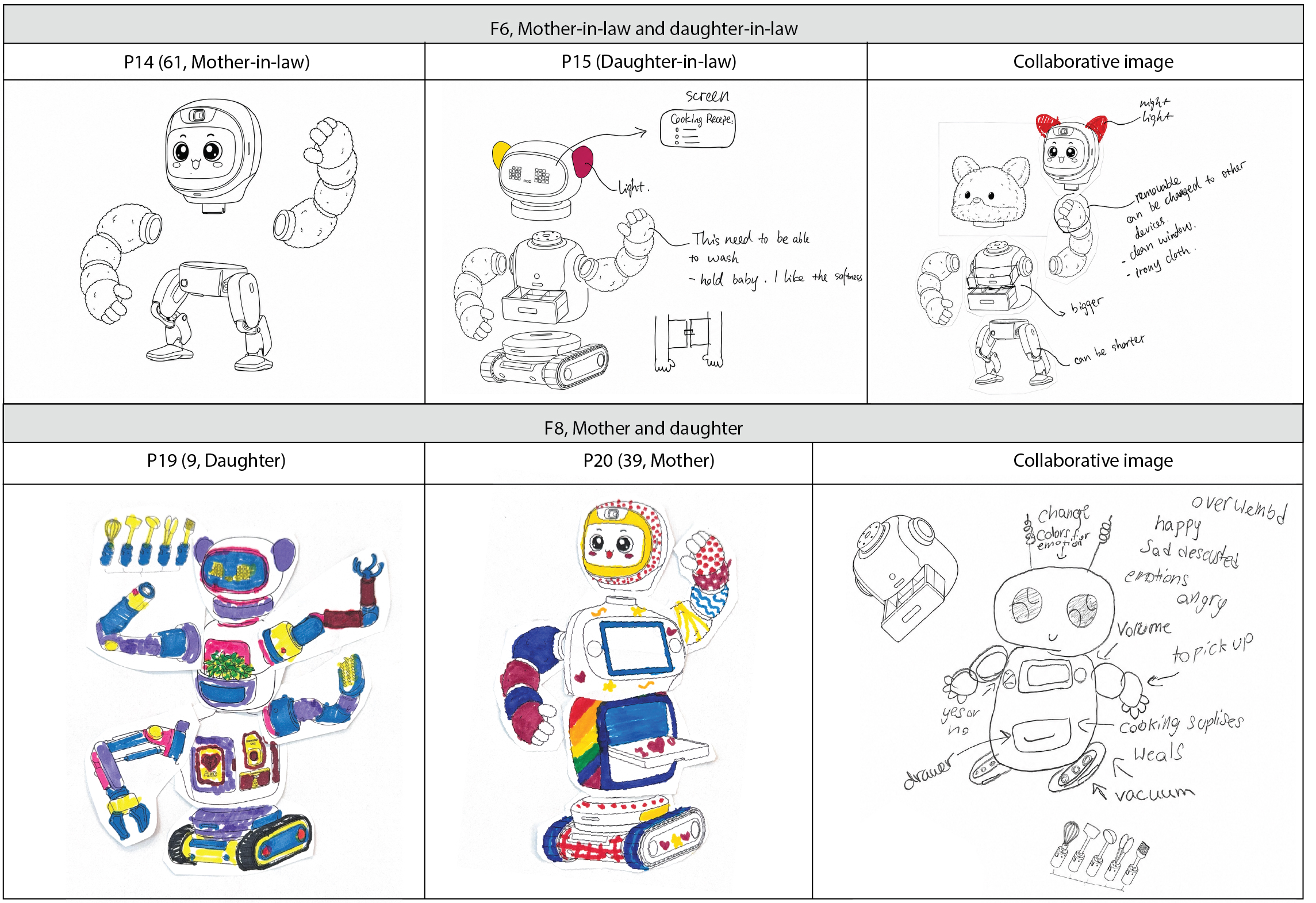}
    \caption{Individual and collaborative robot designs from F6 and F8, illustrating how families gave different weight to particular needs and uses when shaping the shared robot.}
    \Description{Comparison of individual and collaborative robot collages for F6 and F8, showing how the shared configurations incorporated different family needs.}
    \label{fig:4}
\end{figure}

The third form of negotiated sharedness was prioritization: family members did not treat every preference as an equal claim on the shared robot. Prioritization was not equivalent to voting among preferences. Families weighed particular needs, responsibilities, and judgments about what kinds of support were appropriate for the robot to provide.

F4 made need-based prioritization obvious (see \autoref{fig:1}). When the family moved to the shared robot, they did not give each preference equal weight. Their discussion also reflected different positions within intergenerational relations of care, particularly in deciding where the robot's support should be directed. P9$_{\text{57/M}}$ explained that the robot should support \textit{``both emotionally and physically and give priority to what is needed, and what needed the most.''}  \added{To address older family members' health and everyday assistance needs, the family included an upper-body module with a first-aid kit and multiple arms intended to help with household tasks. }Prioritization centered on \textbf{people whose needs} were perceived to require the most support: family members who were seen as needing greater emotional or physical support were given a stronger claim on what the shared robot should provide. Family members' preferences on need did not necessarily carry equal weight in the shared design.

F6 showed that prioritization could also concern which responsibilities were appropriate to delegate to the robot (see \autoref{fig:4}). The household included two participating adults and a five-month-old infant, whose anticipated needs were considered in the shared design. P15$_{\text{35/F}}$ imagined the robot as practical support for managing childcare alongside household work. She proposed arms that could transform into a secure surface for holding the baby: \textit{``while I am cooking, the robot could watch the child.'' } P14$_{\text{61/F}}$ would be more likely to treat the robot \textit{``as a tool, may not feel comfortable letting a robot hold the child and prefer human companionship.''} Therefore, prioritization depended not only on need, but also on family members' willingness to delegate particular responsibilities to the robot and on which forms of support they considered appropriate for robotic involvement. The family was not prioritizing one person's needs over another's as a whole. Instead, different ways of addressing the same childcare need received different weight depending on how acceptable that form of robotic involvement was to family members. Different \textbf{levels of acceptance} therefore shaped which forms of support could become part of the shared design.

In F8 (see \autoref{fig:4}), the shared robot developed primarily around P19$_{\text{9/F}}$'s child-oriented preferences around play, learning and companionship. P20$_{\text{39/F}}$'s household needs such as cooking and cleaning were incorporated later as additional functions. 

Prioritization therefore centered on specific \textbf{needs or uses} instead of one family member as a whole: some uses shaped the overall concept more strongly, while others were incorporated as supporting functions. Specific needs and uses did not necessarily carry equal weight in the shared design.

\added{Family roles shaped how preferences were discussed and considered, but did not necessarily determine whose preferences were ultimately included in the shared robot. In F4, P9$_{\text{57/M}}$ advocated for older family members by framing the decision around who needed the robot's support most. F6 differed in their judgments about whether childcare responsibilities should be delegated to the robot. In F7, the father explicitly encouraged the inclusion of his son's preferences, ensuring that the child's preferences were considered alongside those of the adults, despite their different needs and priorities. In F8, the child's interests shaped the shared robot more strongly than the mother's household-oriented needs. }

Across these cases, sharedness did not require equal weight across family members, needs, or uses. Negotiation established where greater weight should be placed and why, shaped by perceived need, responsibility, and the appropriateness of robotic involvement. \added{These families accommodated their priorities within the eight-module limit. }Prioritization therefore made unequal representation compatible with negotiated sharedness. Together, broadening, coexistence, and prioritization show that families made a robot shared by determining how different preferences would be carried into one design, not by making those preferences the same.

\subsection{Modularity Allows Some Differences to Remain Configurable}
\label{sec:modularity}
Section~\ref{sec:shared} showed how families negotiated what should belong to the shared robot by broadening, preserving, or prioritizing individual preferences. \added{The structured co-design process prompted families to compare and negotiate their preferences, while modularity shaped which decisions could remain open or configurable.} Families could revise individual parts without redesigning the whole robot, turn some differences into interchangeable options, and imagine one shared platform taking different configurations for different people. However, not \added{all differences could be accommodated through modular reconfiguration.} Differences tied to particular components, functions, or interaction modes could remain open or variable. Preferences concerning the robot's overall presence in shared space, such as whether it should remain in the background or follow a family member through the home, still affected the robot as a whole and required negotiation. We examine this flexibility through \textbf{revision, options, and personalization}.

\subsubsection{Revision: Revising Parts Without Starting Over}
\label{sec:revision}
In some families, collaborative design led participants to reconsider which modules best represented their shared needs. Families continued shaping the shared robot even after parts of the design had begun to settle. As the robot developed, an earlier choice could be \textbf{reopened}, while another component could be \textbf{postponed} until the rest of the design became clearer. Families also \textbf{redirected} components or \textbf{reinterpreted} specific functions when their priorities shifted from individual uses toward the shared robot. Modularity allowed these changes to remain focused on particular parts, so revising one decision did not require reconsidering the robot as a whole.

\begin{figure}
    \centering
    \includegraphics[width=1\linewidth]{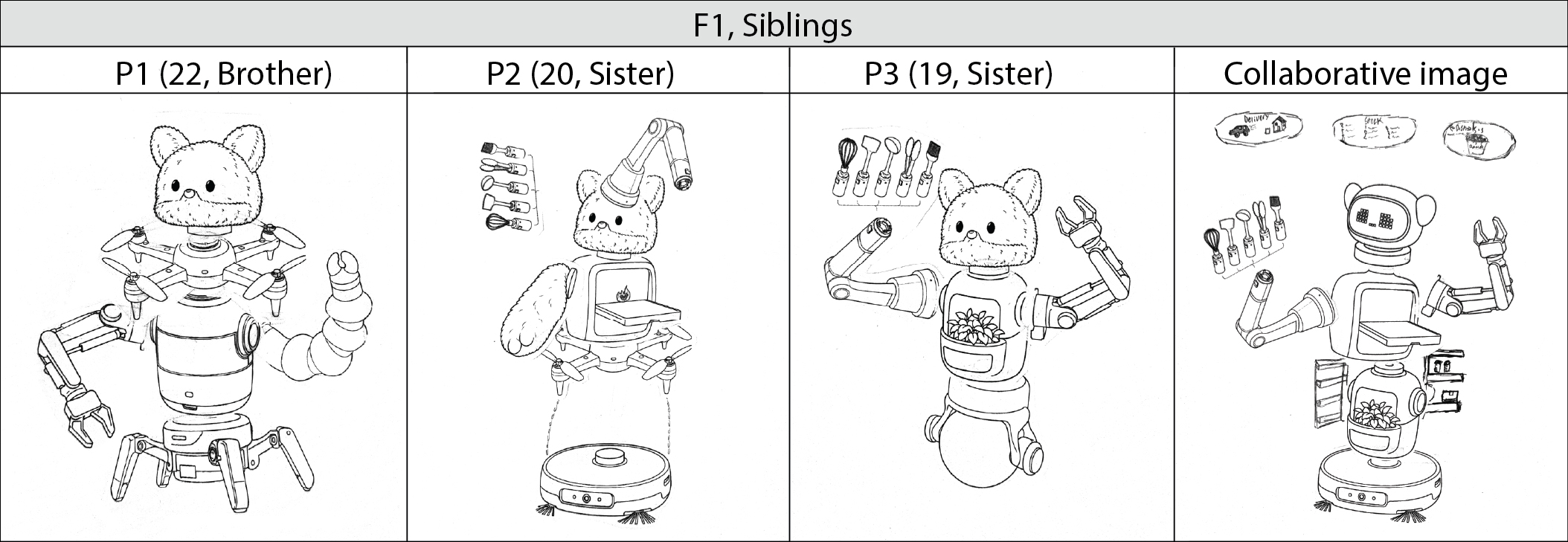}
    \caption{Individual and collaborative robot designs from F1.}
    \Description{The individual robot collages and collaborative robot design for the three siblings in F1, showing the change from animal-like heads in the individual designs to a screen in the shared robot.}
    \label{fig:F1}
\end{figure}

F1 provides a particularly clear example of how a settled decision could be \textbf{reopened}, because the change concerned a feature on which the siblings initially agreed (see Figure \ref{fig:F1}). Their individual robots served quite different purposes. Living in a wooded suburban area, P1$_{\text{22/M}}$ imagined an outdoor robot that could help protect the home, while P2$_{\text{20/F}}$ focused more on cooking and P3$_{\text{19/F}}$ focused on chores. Despite these different purposes, they all used the same furry animal-like head. As they discussed which functions would be useful across the family, they developed the shared modular robot around cooking, storage, inventory management, and cleaning. This led them to reconsider whether the animal-like head still fit the robot they were creating. P1$_{\text{22/M}}$ proposed replacing it with a screen because they could \textit{``click on like apps and different meals,''} prompting the exchange, \textit{``let's switch it.''}  The new screen was then elaborated to display recipes, household inventory, and ordering options. The component that had initially represented their clearest agreement was therefore the one they later replaced. Their initial consensus did not become a permanent commitment; as the shared robot developed, one settled component could be reopened without requiring the rest of the design to be reconsidered.

F11 showed a related strategy of \textbf{postponing} an unsettled decision, leaving one component open while agreement progressed elsewhere in the robot. When their son P27$_{\text{9/M}}$ suggested settling on the head early and insisted to keep the ``sleeping'' module, P28$_{\text{40/M}}$ responded that \textit{``the head is the last thing to make it the least creepy. Let's figure out the functioning.''} The family therefore set appearance aside without treating it as resolved. They first agreed on spider-like legs for navigating stairs, storage, and multiple arms for vacuuming, picking up objects, and cooking. Only after these functional components had taken shape did they return to the head, ultimately incorporating P27$_{\text{9/M}}$'s cloud-like sleeping module into the collaborative robot. Postponement did not remove a difference from the design; it allowed the family to continue making progress while keeping that decision open for later.

Other families revised components in related ways.  F5 showed \textbf{redirecting} a component as the criteria for the shared robot developed. Ideas for the robot's arms initially reflected more individual activities, but the siblings later reconsidered them around what could be useful across family members, redirecting the arm toward a more broadly usable furry hand. F10 showed that revision could also occur through \textbf{reinterpreting}. Components initially associated with P25$_{\text{30/M}}$'s remodeling-oriented ideas were retained in the shared robot but assigned different functions: a camera became a way to obtain information, and the hand could pass objects or charge a phone. The same component ideas could therefore be carried forward while their meanings and uses changed as the shared design developed.

Revision changed the \textbf{finality of agreement}. A shared robot did not have to emerge through a sequence of whole-robot decisions that became permanent once made. The modular structure supported component-level and revisable agreement: some commitments could stabilize while others remained provisional, and an earlier decision could be reopened without undoing agreement elsewhere. Sharedness therefore required enough commitment to move forward, but not permanent commitment to every part of the robot at once.

\subsubsection{Options: Keeping Alternatives Available}
\label{sec:options}
In several families, differences did not have to be settled by choosing one preference for everyone. Instead, participants kept alternative ways of interacting with or configuring the robot available, so that different options could be used by different people or in different situations. Within the modular design, a preference could therefore remain as something that could be enabled, added, removed, or exchanged instead of becoming a permanent household-wide choice. This shifted some negotiations from deciding which preference should ``win'' to deciding which alternatives should remain available and under what circumstances they might be used.

F2 showed how families could preserve \textbf{alternative interaction relationships} with the same robot. P4$_{\text{42/M}}$ imagined a more stationary household worker that operated in the background, with tasks assigned through a local interface and little direct social interaction. P5$_{\text{37/F}}$ wanted a mobile assistant that would stay near her throughout the day and support a more conversational and companion-like relationship. Their collaborative design did not require either relationship to define the robot for both people. Conversational interaction could remain available for P5$_{\text{37/F}}$, while P4$_{\text{42/M}}$ could continue using the robot more instrumentally through task-based controls. As P5$_{\text{37/F}}$ reflected, the robot could have \textit{``a very different relationship with me versus the relationship it has with him.''} Different family members could therefore share the same robot without having to relate to it in the same way. The shared robot was therefore not a compromise form halfway between the two individual collages, but a new configuration in which distinct priorities from both participants remained visible.

F3 made the flexibility through \textbf{alternative interaction modes} by using modules to distinguish between core and changeable functions. The couple had different preferences for voice versus device-based interaction, but the collaborative design did not require them to choose one mode for everyone. When reflecting on what had been easiest to agree on, P6$_{\text{33/F}}$ answered, \textit{``Making that function optional.''} Voice interaction and device-based control could therefore both remain available. The same logic extended to the robot's physical configuration: medical and diagnostic functions formed a more stable base, while arms, a tail, and task-specific tools could be attached or changed for cleaning, comforting, or medical tasks. Their collaborative collage reflected this distinction, organizing the robot around a common central body while leaving several appendages interchangeable. The couple distinguished what needed to remain shared from what could remain configurable, turning some differences into options that could be selected as needed.

F7 extended this pattern to \textbf{alternative embodied and task configurations}. The family imagined changing heads, arms, and task-related parts as the robot moved among cooking, household work, and companionship or entertainment. Different needs could therefore be addressed by changing the robot's configuration rather than requiring one embodied arrangement to serve every use.

Across these cases, options changed \textbf{what families needed to agree on}. Families did not always need to settle which single capability, interaction style, or tool should permanently define the shared robot. Instead, they could agree on a common platform while preserving selected differences as alternative configurations. Modularity therefore allowed some disagreements to remain unresolved at the level of preference while still being resolved at the level of use: families could disagree about which option was preferable without requiring everyone to live with the same choice.

\subsubsection{Personalization: Configuring One Robot for Different People}
\label{sec:personalization}
In some families, sharing one robot did not mean designing one configuration. They designed a modular platform that could accommodate different family members through different modules, functions or forms. Personalization therefore concerned how one shared robot could remain responsive to who was using it.

F9 showed how specific modules could be reconfigured to meet different family members' particular needs. Around this shared base, detachable arms and tools could be swapped for different users and activities. P22$_{\text{7/M}}$ centered his robot on a drone, imagining that it could fly, move between floors, and even carry him away in an emergency. The family kept the drone for moving upstairs and downstairs in the shared robot. P22$_{\text{7/M}}$ could attach a gaming arm in the evening to play video games with his father, P24$_{\text{32/M}}$. P21$_{\text{6/F}}$ s playful interests were represented through art/drawing and entertainment-oriented attachments. P23$_{\text{33/F}}$ had designed around cooking, recipes, houseplants, gardening, storage, and cleaning. Her plants were dropped from the collaborative robot \added{to meet the eight-module limit}, but the screen for recipes, cooking arm, storage, and vacuuming functions remained. P24$_{\text{32/M}}$ similarly emphasized practical household support, including cooking, picking up toys, and cleaning, several of which were carried into the final configuration. Modularity let particular needs remain associated with particular modules, while those modules could also be adapted to support shared activities. Personalization occurred through how different family members' needs were materially distributed across one shared robot.

F6 showed that \textbf{different users could receive different forms}, while also revealing a limit to how much those forms should continue to change. The family imagined a more functional configuration for adults and a more playful, furry animal-like form for the child. Their collaborative collage retained P14$_{\text{61/F}}$'s more humanoid head while incorporating the night-light ears from the other design. P15$_{\text{35/F}}$ explained that the robot could \textit{``switch into a form for playing with children''} and \textit{``become a normal form for interacting with adults.''} However, they also anticipated that the child-oriented form could acquire relational meaning over time. The furry head might become a bear, rabbit, or mouse that the child could name and treat \textit{``almost like an interactive pet.''} Once the child became attached to one identity, they argued that it should remain recognizable: \textit{``If the child initially chose a mouse, it would always remain a mouse.''} Some personalized forms may therefore need to stabilize. A component could be technically replaceable while becoming socially important to keep consistent for a particular person.

F8 extended this idea through \textbf{user-specific configuration} at the level of function. P19$_{\text{9/F}}$ proposed that robot could recognize \textit{``who is this?''} and provide different resources depending on the user, such as toys for her and cooking supplies for her mom. Her mom summarized the idea as having \textit{``different compartments''} and \textit{``different functions for different people.''} Personalization did not require separate robots for different family members; different needs could be organized within the same shared platform.

Across these cases, personalization changed \textbf{what it meant to share one robot}. The shared element did not have to be one uniform configuration or experience; it could instead be the platform through which different family members received different capabilities, resources, or forms. At the same time, personalization did not imply endless reconfiguration. As particular configurations acquired personal or relational meaning, stability could become as important as variation. Modularity therefore gave families room to negotiate both where the robot should differ across people and where it should remain recognizable and consistent.

\section{Discussion}

Our findings \added{highlight two related processes in designing a shared family robot. Families negotiated how individual preferences would be represented in one robot through broadening, coexistence, and prioritization. The modular toolkit supported these negotiations by allowing families to revisit individual component decisions, keep alternatives available, and explore different configurations of the same robot for different members.} We discuss these findings in relation to sharedness in family HRI, the role of modularity in negotiating plurality, and the design of configurable family robots.

\subsection{What Makes a Robot \textit{``Ours''}}
\subsubsection{Negotiated Sharedness}

Our findings suggest that a family robot becomes ``ours'' through how family members determine which needs and preferences should shape the shared robot, and in what form or with what weight. %
We describe this \added{process} as \textbf{negotiated sharedness}: \added{through discussion and negotiation, family members determine how different preferences are represented in one shared embodied robot, even without fully agreeing on every aspect of its form and functions. }

Studies of multi-user smart homes have documented uneven access and control across household members \cite{geeng2019s}, and work on shared domestic systems has shown how people continually coordinate preferences around technologies that affect everyone \cite{niemantsverdriet2017perspective, lee2024we}. Recent family-centered work describes domestic technology use as a dynamic process of tension management among people with different priorities \cite{sun2026families}. Family-centered HRI similarly emphasizes that families are relational systems, where members' roles and relationships shape how they interact with the robots \cite{cagiltay2024toward}. \added{Empirical HRI studies have examined how families negotiate information-sharing and privacy boundaries and collectively develop preferences for household robots \cite{levinson2024our, levinson2026family, li2026s}. Building on these studies, our findings resonate with perspectives on negotiated order \cite{strauss1978negotiations} and boundary objects \cite{star2025institutional}, which help explain how people can develop shared arrangements while maintaining different perspectives. We extend these perspectives by showing how family members negotiate such differences into the form, functions, and possible configurations of one shared embodied robot.} 

\added{The tensions underlying negotiated sharedness were also shaped by family members' relationships and responsibilities toward one another. In sibling groups (F1, F5), negotiations involved balancing individual interests with broader household usefulness, while couples (F2, F3) negotiated different expectations of autonomy and interaction with the robot. In parent–child families, parents could actively invite children's input (F7) or postpone particular design decisions without rejecting a child's preference (F11), while children's priorities could also shape the shared robot's main design (F8). Intergenerational relationships (F4, F6) brought questions of care and responsibility into particular focus. }Our prioritization cases show that family members did not always treat preferences as equivalent claims. They also considered who needed support, what responsibilities the robot should take on, and \added{which caregiving and household responsibilities they felt comfortable delegating to a robot without keeping within the family}. Domestic technology research similarly shows that automation is tied to household work and care \cite{strengers2019protection,frampton2026domestic}. Feminist HCI further draws attention to how design can distribute agency and benefits unevenly across users \cite{bardzell2010feminist}. \added{Family roles shaped the grounds for negotiation without necessarily determining whose preferences prevailed.}

Negotiated sharedness therefore differs from finding the preference that satisfies the largest number of family members. \added{Families also negotiated which values should guide the shared robot's design, such as privacy (F2), care (f4, F6), household responsibilities (F1, F7, F11), or enjoyment (F8, F9). Families could agree on one robot while continuing to value different things about it. }What became shared was an arrangement in which different preferences had been given a place, scope, or relative weight within the same robot.

\subsubsection{Sharedness Without Full Consensus}
\added{When multiple people use the same object, they must share it and negotiate how it is used. For a shared robot, this negotiation can extend to its physical configuration. While the forms of negotiation identified in Section~\ref{sec:shared} are not specific to modular design, the modular structure of the toolkit gave families a way to express those decisions through separable robot components. Therefore, \textbf{modularity supported sharedness without full consensus}. Families could agree on one shared robot without finalizing every component or configuration. For example, in F11,} the family set aside the robot's head while continuing to establish its functional structure. In F1, the siblings later revised a head they had initially selected together as the shared robot took shape. \added{Families could therefore commit to some parts of the shared robot while keeping others open to revision.}

Modularity also gives unsettled decisions a productive role in shared design. F3 retained both voice interaction and device-based control by making one interaction mode optional. \added{Although these interaction options did not themselves require physical modularity, the family applied a similar approach to embodied design by retaining interchangeable components for different tasks.} \citet{maclean1990user} framed tailorability as a way for systems to remain responsive to diverse users and situations. Work on interpretive openness has shown the value of allowing multiple meanings to coexist \cite{sengers2006staying}. \added{Our findings extend these perspectives by showing how physical configurability can become a resource for negotiation among users, allowing families to agree on which alternatives should remain available rather than which one should prevail.}

Our work also contributes to how personalization is understood in modular robotic systems. \added{Prior HRI research has examined personalization across multiple users through adaptive robot services and flexible agent embodiment \cite{lee2012personalization, reig2020not}. }\citet{chen2026robots}'s work has shown how configurable robots can adapt to an individual user's preferences, changing tasks, and evolving needs \cite{chen2026robots}. Our findings extend \added{these perspectives by examining how personalization is negotiated among interdependent family members sharing one embodied robot.} F8 and F9 showed that different family members could receive different functions, resources, or modules while using the same robot. The shared element therefore could remain the robotic platform even when its configuration varied across people and situations. \added{Personalization in this context becomes a collective design consideration rather than solely an individual preference.}

\added{However, not all family differences could be accommodated through modular reconfiguration. }Modularity was useful when a difference could be separated into components, functions, or interaction modes that could be used differently. \added{But differences concerning the robot's physical presence could not always be accommodated simultaneously.} For example, in F2, P4$_{\text{42/M}}$ wanted the robot to remain in the background, while P5$_{\text{37/F}}$ wanted it to follow her throughout the day. Their interaction styles could remain different, but the same embodied robot still had to occupy one physical space. Similarly, in F5,  P12$_{\text{18/F}}$ preferred a robot in the kitchen, while P13$_{\text{9/F}}$ wanted it to follow her around. Their shared design settled on a mobile \added{robot} that family members could call over when needed. Thus, the boundary of modularity was whether it could vary for one family member without also changing the robot's behavior for others.

\added{In short, modularity can reduce the scope of decisions that require family-wide consensus, but it does not eliminate the need for negotiation. For example, F3 could retain both voice and device-based interaction as options, while F2 still needed to negotiate whether the shared robot should remain in the background or follow them at home. The value of modularity is to allow families to distinguish what can remain individually configurable from what must be collectively negotiated.}

\subsection{Design Implications for Configurable Family Robots}
\label{sec:family_implications}

The preceding sections show that families did not make a robot shared by eliminating their differences. \added{Families negotiated which preferences to retain or prioritize. Modularity supported these negotiations by allowing some decisions to remain revisable and different preferences to be accommodated through alternative configurations. Building on existing research on configurable systems \cite{maclean1990user,joshi2025social,chen2026robots}, we focus on the challenges of configurability when multiple family members share one embodied robot. Because our study used paper-based co-design, these implications are proposed directions for future robot design; their use in everyday homes remains to be evaluated.} We therefore argue that family robots should support \textbf{negotiated configurability}: the goal is not to make every component endlessly changeable, but to help families decide what should remain shared, what can vary, what should become stable, and who can make those decisions. Four implications follow from this principle; Table~\ref{tab:family_implications} summarizes them.

\begin{table*}[t]
\caption{Design implications for negotiated configurability in family robots, their empirical grounding, and proposed design moves for future configurable robots.}
\label{tab:family_implications}
\small
\renewcommand{\arraystretch}{1.25}
\begin{tabular}{
  >{\raggedright\arraybackslash}p{0.23\textwidth}
  >{\raggedright\arraybackslash}p{0.34\textwidth}
  >{\raggedright\arraybackslash}p{0.35\textwidth}
}
\toprule
\textbf{Implication} & \textbf{Finding it rests on} & \textbf{Example design moves} \\
\midrule

Support more than one valid configuration &
Families kept alternative interaction relationships and modes available (F2, F3), and configured different modules, functions, or resources around different family members (F8, F9) (Sections~\ref{sec:options}, \ref{sec:personalization}). &
Per-user or per-situation configurations; interchangeable interfaces and tools; saved configuration profiles; one shared platform that can present different functions to different users. \\

\addlinespace

Separate what can change from what should stay stable &
Families reopened or postponed some component decisions (F1, F11), while F6 anticipated that a technically replaceable form could become important to keep stable once attachment developed (Sections~\ref{sec:revision}, \ref{sec:personalization}). &
Mark components as variable, shared, or stable; protect socially meaningful forms from routine replacement; allow families to revise these designations over time \added{while respecting other family members' preferences for stability}. \\

\addlinespace

Make configuration changes legible and reversible &
Families revised individual components without reopening the whole robot (F1, F11) and kept multiple alternatives available instead of selecting one permanent option (F2, F3) (Sections~\ref{sec:revision}, \ref{sec:options}). &
Show active modules and who they are for; preview proposed changes; save and restore configurations; maintain a visible history of changes; support temporary trials before committing. \\

\addlinespace

Make authority over change explicit &
Families did not give every preference equal weight. Need, responsibility, and judgments about appropriate robotic involvement shaped what entered the shared robot (F4, F6, \added{F8}) (Section~\ref{sec:prioritization}). &
Different permissions for personal and household-wide changes; notification or approval for consequential reconfiguration; role-appropriate permissions; shared review for monitoring, health, childcare, or shared-space functions. \\

\bottomrule
\end{tabular}
\end{table*}

\paragraph{\textit{\textbf{Support more than one valid configuration.}}}
A shared family robot should not assume that agreement ends in one configuration that everyone uses in the same way. F2 and F3 showed that family members could prefer different relationships or interaction modes while agreeing that more than one option should remain available. F8 and F9 extended this pattern across users: different family members could receive different functions, resources, or modules from the same robot. Systems should therefore \added{support different configurations for family members sharing one robotic platform.} These might take the form of user profiles, interchangeable interfaces and tools, or saved configurations for particular people and situations \cite{zeng2019understanding}. Commercial smart-home systems already provide a limited version of this idea through user recognition and personalized profiles, such as Google Home's Voice Match and Alexa's Voice Profiles \cite{googleVoiceMatch, amazonAlexaPersonalization}. Family robots could extend this \added{approach to physical configurations, allowing different members to use different components or functions within one shared robot. However, supporting multiple configurations may also introduce practical costs. In F1, participants anticipated that more components could increase maintenance, while F6 emphasized the need for easily removable and washable parts. Future designs should therefore consider who would reconfigure the robot, how often, and how effort, maintenance, component compatibility, and safety might affect everyday family use.}

\paragraph{\textit{\textbf{Separate what can change from what should stay stable.}}}
Configurability should be selective rather than uniform. F1 and F11 showed that some component decisions benefited from remaining open: a settled part could be reconsidered, or one decision could be postponed while the rest of the robot developed. F6 revealed the opposite possibility. A furry animal-like head was technically replaceable, yet participants anticipated that once a child named and became attached to a particular animal form, changing it could disrupt the relationship; a mouse should remain the mouse. A family robot should therefore distinguish components that are expected to vary from those that have become important through familiarity, attachment, or shared recognition. Systems could allow families to mark parts as variable, shared, or stable and revise those designations as relationships with the robot develop. 

\paragraph{\textit{\textbf{Make configuration changes legible and reversible.}}}
Our participants did not always settle the robot all at once. F1 reopened an earlier component decision, F11 left one decision unresolved while others progressed, and F2 and F3 preserved alternatives that could be selected later. These patterns suggest that configuration should be treated as an ongoing family process. A robot could show which modules and settings are currently active, who or what they are intended for, and how the present configuration differs from an earlier one. Families could preview a change before applying it, temporarily try a configuration, or return to a previously agreed state. Making changes visible and reversible would allow disagreement to remain focused on the part being changed. It would also make earlier family decisions easier to revisit as needs change \cite{haake1993take}.

\paragraph{\textit{\textbf{Make authority over change explicit.}}}
The ability to reconfigure a shared robot is itself a household resource, and not every family member or every type of change necessarily carries the same consequences. In F4, support was directed more strongly toward family members perceived as needing it most. In F6, the family considered which forms of childcare support were appropriate to delegate to a robot. In F8, child-oriented uses shaped the shared robot more strongly, while cooking and cleaning were incorporated as additional functions. These cases suggest that reconfiguration should not always be treated as an individual choice with equal consequences for everyone. Configurable family robots should therefore represent not only what can change, but who can initiate, approve, or reverse a change \cite{geeng2019s, davidoff2006principles}. Personal interface preferences or task tools may reasonably be controlled by an individual user, while changes involving cameras, microphones, health monitoring, childcare, or shared spaces may require notification or agreement from others \cite{sun2021child, saqib2025bystander}.

\subsection{Limitations and Future Directions}
This study focused on speculative family robot design without involving long-term interaction with functioning modular robots. Participants reasoned through concrete household situations and produced material robot configurations, but their preferences and negotiations may differ once a robot is embedded in everyday life. Actual use would introduce practical concerns such as maintenance, breakdown, effort required to reconfigure components, changing routines, and accumulated attachment. \added{We did not examine who would be willing or able to swap physical components, how frequently reconfiguration would occur, or how much time and effort it would require. For future work,} longitudinal deployments of functional or higher-fidelity modular prototypes could examine \added{how these practical demands, including maintenance, component compatibility, and safety, shape families' ability to accommodate different preferences and sustain negotiated sharedness over time.}

The co-design toolkit also shaped the space of possible responses. We intentionally provided a broad set of unlabeled modules and allowed participants to reinterpret, annotate, modify, or replace them with their own drawings. Several families did move beyond the provided visual vocabulary, including F2's fully hand-drawn shared design. Nevertheless, the available forms inevitably made some possibilities more immediately visible than others. Future work could compare modular stickers with more open-ended sketching, physical prototyping, or functional robotic modules to examine how different materials influence both individual design and family negotiation.

Our study also deliberately limited individual and shared designs to two to eight primary modules. \added{Although the limit was intended to encourage manageable designs and potential trade-offs, its observed influence varied. Families could consider the limit without exceeding it, while F9's omission of a plant-related component was directly tied to the constraint. The limit may also have influenced design choices in less explicit ways. We therefore distinguish decisions arising from family members' expressed needs and preferences from those prompted by the study constraint where the session records allow. }Future studies could allow unrestricted configurations, or introduce realistic constraints such as price, physical space, energy use, maintenance, or the effort required to change components.

Finally, our 11 families represented varied ages and household compositions but do not capture the full diversity of family structures, cultural expectations, caregiving arrangements, or experiences with robots. The needs of very young children were also represented indirectly: the five-month-old child in F6 and three-year-old child in F9 were present but were not participants, while the four-year-old child in F11 participated only informally in the activity. Future work should develop age-appropriate participatory approaches that allow younger children to contribute more directly while also extending this research to a broader range of multigenerational, caregiving, and nontraditional households. Repeated studies with the same families may be especially valuable, as the relative importance of household needs—and which aspects of a robot should remain stable or configurable—may shift as children grow, health conditions change, household responsibilities are redistributed, and relationships with the robot develop over time.

\section{Conclusion}
This study examined how family members with different robot preferences create one shared domestic robot and how modularity becomes part of that process. \added{Using a modular co-design approach, we asked family members to first design robots individually, then discuss their preferences and collaboratively construct one shared robot.} Across 11 families, sharedness did not depend on family members wanting the same robot. Families broadened some preferences, allowed others to coexist, and gave greater weight to particular needs, producing what we call negotiated sharedness. Modularity gave families ways to carry these differences into one shared robot. Decisions could be revised, alternatives could remain available, and configurations could vary across family members. Together, these findings show that one robot can become ``ours'' while continuing to accommodate meaningful differences within the family. We therefore call for configurable family robots that support multiple valid configurations, balance flexibility with stability, make changes visible and reversible, and make authority over reconfiguration explicit.

\bibliographystyle{ACM-Reference-Format}
\bibliography{0-references}

\appendix

\section{Qualitative Coding Framework}
\label{app:codebook}

\added{Table~\ref{tab:codebook} presents the coding framework,
including initial codes, definitions, coding criteria,
and representative transcript excerpts.}

\input{family_codebook}

\end{document}

%% file: family_codebook.tex
\begingroup
\small
\setlength{\tabcolsep}{4pt}
\renewcommand{\arraystretch}{1.25}

\newlength{\CodebookContentWidth}
\setlength{\CodebookContentWidth}{\dimexpr\linewidth-8\tabcolsep\relax}
\begin{longtable}{@{}
    >{\raggedright\arraybackslash}p{0.14\CodebookContentWidth}
    >{\raggedright\arraybackslash}p{0.19\CodebookContentWidth}
    >{\raggedright\arraybackslash}p{0.26\CodebookContentWidth}
    >{\raggedright\arraybackslash}p{0.31\CodebookContentWidth}
    >{\centering\arraybackslash}p{0.10\CodebookContentWidth}
@{}}

\caption{Qualitative coding framework used in the family
robot co-design analysis. The table presents thematic
categories, initial codes, coding criteria, and
representative transcript excerpts.}
\label{tab:codebook}\\

\toprule
\textbf{Theme / Category} &
\textbf{Initial Codes} &
\textbf{Definition and Coding Rules} &
\textbf{Representative Transcript Excerpt} &
\textbf{Families} \\
\midrule
\endfirsthead

\toprule
\textbf{Theme / Category} &
\textbf{Initial Codes} &
\textbf{Definition and Coding Rules} &
\textbf{Representative Transcript Excerpt} &
\textbf{Families} \\
\midrule
\endhead

\midrule
\multicolumn{5}{r}{
\textit{Continued on next page}
}\\
\endfoot

\bottomrule
\endlastfoot

\rowcolor{black!10}
\multicolumn{5}{l}{
\textbf{Individual Robot Preferences}
}\\*

\multicolumn{5}{@{}p{\linewidth}@{}}{
\textit{Preferences articulated by individual family
members before collaborative design, including intended
roles, interaction, presence, and embodiment.}
}\\*

\addlinespace

\textbf{Role and Function} &

Delegating domestic labor;
emotional support;
work assistance;
learning and play;
caregiving. &

The intended responsibilities, capabilities, and
beneficiaries of the robot. This category captures
what participants expected the robot to do, whom
it would support, and the purposes underlying
their individual designs. &

\textit{``Its main purpose is really to provide
emotional support.''}
(F4, P8)

\smallskip

\textit{``I need an assistant guy who can pass me
my tools.''}
(F10, P25) &

-- \\

\addlinespace

\textbf{Interaction} &

Voice interaction;
device-based control;
conversational engagement;
physical interaction;
minimal interaction. &

Preferred ways of communicating with, controlling,
or engaging with the robot. This includes both
instrumental interaction, such as assigning tasks,
and more conversational or socially oriented
relationships. &

\textit{``Voice would be best. You call it,
and it responds.''}
(F4, P9)

\smallskip

\textit{``Like having a conversation with
it---talking to it.''}
(F5, P13) &

-- \\

\addlinespace

\textbf{Presence} &

Fixed location;
following users;
background presence;
on-demand mobility;
spatial positioning. &

The preferred location, mobility, and spatial
relationship between the robot and its users.
This includes whether the robot should remain
stationary, follow a person, or become available
only when needed. &

\textit{``I think I would probably put it in
a fixed place, such as the kitchen.''}
(F5, P12)

\smallskip

\textit{``I would have it follow me around.''}
(F5, P13) &

-- \\

\addlinespace

\textbf{Embodiment} &

Humanoid appearance;
animal-like appearance;
mechanical form;
expressive features;
tactile comfort. &

Preferences concerning the robot's physical form,
appearance, bodily features, and materials.
This category includes how participants associated
particular forms with comfort, familiarity,
practicality, or social engagement. &

\textit{``I want it to feel like a proper
person.''}
(F6, P14)

\smallskip

\textit{``Adding an animal-like head balances
that out a little.''}
(F5, P12) &

-- \\

\addlinespace

\rowcolor{black!10}
\multicolumn{5}{l}{
\textbf{Family Negotiation Strategies}
}\\*

\multicolumn{5}{@{}p{\linewidth}@{}}{
\textit{Ways in which family members negotiated
different individual preferences when developing
one shared robot. These strategies describe social
negotiation processes and are not treated as
effects unique to modularity.}
}\\*

\addlinespace

\textbf{Broadening} &

Expanding beneficiaries;
generalizing functions;
reframing personal preferences
as family needs;
extending contexts of use. &

An initially individual preference is expanded
to address the needs or activities of additional
family members.

Unlike coexistence, which retains distinct
preferences together, broadening extends the
scope or relevance of an existing idea beyond
its original beneficiary or purpose. &

\textit{``Older adults, children, and
middle-aged adults should all be able
to use it.''}
(F5, P13) &

3 / 11 (F5, F9, F10)\\

\addlinespace

\textbf{Coexistence} &

Retaining distinct preferences;
combining independently
motivated ideas;
accommodating multiple needs;
preserving different functions. &

Distinct preferences remain represented
within one shared design without necessarily
being transformed into one common preference.

Coexistence is coded when different ideas or
their underlying motivations remain identifiable
in the collaborative outcome, rather than
being generalized into a single shared purpose. &

\textit{``For the two storage layers,
I decided on the upper layer,
and P13 wanted the lower layer.''}
(F5, P12)

\smallskip

\textit{``It includes everyday household
chores and cooking, but it also accommodates
the child's entertainment.''}
(F7, P17) &

8 / 11 (F1, F2, F3, F5, F7, F8, F9, F11)\\

\addlinespace

\textbf{Prioritization} &

Weighting needs;
giving precedence to particular users;
yielding preferences;
omitting less essential ideas;
prioritizing care. &

Selected needs, preferences, or family members
receive greater weight during collaborative
decision-making.

Prioritization is identified through expressed
judgments about importance, responsibility,
appropriateness, or family needs.

Decisions arising from family members' own priorities are distinguished from selections prompted by the activity's module-number constraint. &

\textit{``Try to take care of the older
adults as much as possible.''}
(F4, P9)

\smallskip

\textit{``Give priority to what is needed.''}
(F4, P9) &

 3/ 11 (F4, F6, F8)\\

\addlinespace

\rowcolor{black!10}
\multicolumn{5}{l}{
\textbf{Roles of Modularity}
}\\*

\multicolumn{5}{@{}p{\linewidth}@{}}{
\textit{How separable, replaceable, and configurable
robot components served as material design resources
through which families explored, represented,
and adjusted negotiated decisions.}
}\\*

\addlinespace

\textbf{Revision} &

Reopening component decisions;
replacing selected parts;
reconsidering earlier choices;
postponing component decisions. &

A previously proposed, provisional, or settled
component decision is reopened, modified,
replaced, reinterpreted, or deferred while
other aspects of the shared design remain
settled or continue developing.

Revision differs from options because it concerns
reconsidering a design decision, rather than
maintaining multiple alternatives for future use.

Initial component selection alone is not coded
as revision. &

\textit{``We'll do the head last.''}
(F11, P28)

\smallskip

\textit{``This hand could hold a cup or carry things.
It looks more like a human hand, so it has a
stronger grip.''}
(F5, P12) &

5 / 11 (F1, F2, F5, F10, F11) \\

\addlinespace

\textbf{Options} &

Keeping alternatives available;
making functions optional;
avoiding permanent selections;
interchangeable tools;
replaceable components. &

Multiple alternative components, functions,
or configurations remain available rather
than requiring a single permanent choice.

Unlike revision, options concerns the continued
availability of alternatives.

Physical component alternatives are distinguished
from software-based interaction options, which
alone do not demonstrate embodied modularity. &

\textit{``Maybe we give the option.''}
(F2, P5)

\smallskip

\textit{``As long as the attachment at the
end can be replaced, that would be fine.''}
(F6, P15) &

5 / 11 (F2, F3, F6, F7, F8)\\

\addlinespace

\textbf{Personalization} &

User-specific configurations;
differentiated functions;
allocating resources by user;
interchangeable forms;
user-specific capabilities. &

Family members envision different components,
configurations, functions, or material resources
for different users while retaining one
shared robotic platform.

Unlike options, personalization explicitly
connects variation to the needs, preferences,
or relationships of particular family members.

Personalization may co-occur with options when
different alternatives are retained for
different users. &

\textit{``When this head is attached and
the robot is with the child, it becomes
the child's little companion.''}
(F7, P17)

\smallskip

\textit{``Different compartments, and
it has different functions for
different people.''}
(F8, P20) &

5 / 11 (F4, F6-F9)\\

\addlinespace

\rowcolor{black!10}
\multicolumn{5}{l}{
\textbf{Contextual and Analytical Codes}
}\\*

\multicolumn{5}{@{}p{\linewidth}@{}}{
\textit{Additional analytical categories used to
contextualize family negotiation, study constraints,
the influence of co-design materials, and the
practical and relational limits of modularity.
These are not presented as separate findings themes.}
}\\*

\addlinespace

\textbf{Family Authority} &

Parental influence;
child advocacy;
need-based decisions;
decision-making responsibility;
deferring to family members. &

How family members influence proposals,
challenge or support preferences,
defer to others, and shape decisions
about what enters the shared robot.

This category attends to the roles,
responsibilities, and unequal influence
that may shape family negotiation. &

\textit{``Try to take care of the
older adults as much as possible.''}
(F4, P9)

\smallskip

\textit{``Give priority to what is
needed.''}
(F4, P9) &

-- \\

\addlinespace

\textbf{Module Constraints} &

Counting modules;
narrowing choices;
facilitator reminders;
constraint-driven omission;
combining components
within the limit. &

References to the two-to-eight-module limit
and decisions explicitly shaped by
this activity constraint.

This code distinguishes choices prompted
by the study procedure from family-driven
decisions about priorities.

Reaching the limit alone does not establish
that a particular preference was omitted
because of the constraint. &

\textit{``We already have one, two,
three, four, five here, so at most
we can add three more.''}
(F7, P18) &

-- \\

\addlinespace

\textbf{Extending the Toolkit} &

Drawing new components;
rejecting provided forms;
modifying existing parts;
reinterpreting components;
combining predefined elements. &

Instances in which participants modified,
reinterpreted, or moved beyond the
provided modular design materials.

This includes participant-generated designs,
new functions assigned to illustrated parts,
and adaptations of the provided
component vocabulary. &

\textit{``They were insufficient
to fully express our needs.''}
(F2)

\smallskip

\textit{``You can combine them into
one piece, and that's what we did.''}
(F2, P5) &

-- \\

\addlinespace

\textbf{Stability and Attachment} &

Anticipating attachment;
preserving meaningful forms;
resisting replacement;
maintaining familiarity;
relational continuity. &

Instances in which a technically
replaceable component is considered
important to preserve because of
familiarity, attachment, recognition,
or emotional significance.

This category captures relational limits
to reconfiguration, where the ability
to change a component does not
necessarily make changing it desirable. &

\textit{``Thinking about it now, I feel that the
furry head used with children should probably
stay consistent because the child might become
attached to it.''} (F6, P15)

\smallskip

\textit{``So if the child initially chose a mouse,
it would always remain a mouse.''}
(F6, P15) &

-- \\

\addlinespace

\textbf{Practical Feasibility} &

Ease of component removal;
maintenance;
reconfiguration effort;
component compatibility;
safety;
coordination of shared use. &

Anticipated practical demands of
using, maintaining, or reconfiguring
a shared modular robot.

This category includes both concerns
about practical effort and suggestions
for making reconfiguration easier.

These codes capture speculative
considerations rather than actual
long-term deployment experiences. &

\textit{``It should be easy to remove,
maybe with a zipper.''}
(F6, P15) &

-- \\

\end{longtable}

\noindent
{\footnotesize
\textit{Note.}
Analytical categories were nonexclusive, and multiple codes or themes could occur within the same family. Counts indicate the number of families (out of 11) in which each theme was identified. Representative excerpts illustrate the analytical categories instead of documenting all coded instances. For example, F11
demonstrated coexistence by retaining the
child's sleep-related preference alongside
household functions, while also demonstrating
revision by postponing the head decision.
Similarly, F9 demonstrated broadening through
a screen used by multiple family members and
personalization through user-specific modules
and functions.
}

\endgroup

%% file: 0-references.bib
@inproceedings{cagiltay2023designing,
  title={Designing for in-home long-term family-robot interactions: Family preferences, connection-making, and privacy},
  author={Cagiltay, Bengisu},
  booktitle={Extended Abstracts of the 2023 CHI Conference on Human Factors in Computing Systems},
  pages={1--6},
  year={2023}
}

@article{niemantsverdriet2017perspective,
  title={A perspective on multi-user interaction design based on an understanding of domestic lighting conflicts},
  author={Niemantsverdriet, Karin and Van Essen, Harm and Eggen, Berry},
  journal={Personal and ubiquitous computing},
  volume={21},
  number={2},
  pages={371--389},
  year={2017},
  publisher={Springer}
}

@book{strauss1978negotiations,
  title={Negotiations: Varieties, contexts, processes, and social order},
  author={Strauss, Anselm L and others},
  volume={114},
  year={1978},
  publisher={Jossey-Bass, San Francisco}
}

@incollection{star2025institutional,
  title={Institutional ecology,‘translations,’and boundary objects: Amateurs and professionals in Berkeley’s Museum of Vertebrate Zoology, 1907--1939},
  author={Star, Susan Leigh and Griesemer, James R},
  booktitle={Scaffolding: Selected Contributions of James R. Griesemer to History, Philosophy, and Biology},
  pages={125--153},
  year={2025},
  publisher={Springer}
}

@book{friedman2026value,
  title={Value sensitive design: Shaping technology with moral imagination},
  author={Friedman, Batya and Hendry, David G},
  year={2026},
  publisher={The MIT Press}
}

@inproceedings{miller2007value,
  title={Value tensions in design: the value sensitive design, development, and appropriation of a corporation's groupware system},
  author={Miller, Jessica K and Friedman, Batya and Jancke, Gavin and Gill, Brian},
  booktitle={Proceedings of the 2007 ACM International Conference on Supporting Group Work},
  pages={281--290},
  year={2007}
}

@article{bjorgvinsson2012agonistic,
  title={Agonistic participatory design: working with marginalised social movements},
  author={Bj{\"o}rgvinsson, Erling and Ehn, Pelle and Hillgren, Per-Anders},
  journal={CoDesign},
  volume={8},
  number={2-3},
  pages={127--144},
  year={2012},
  publisher={Taylor \& Francis}
}

@inproceedings{hiniker2016not,
  title={Not at the dinner table: Parents' and children's perspectives on family technology rules},
  author={Hiniker, Alexis and Schoenebeck, Sarita Y and Kientz, Julie A},
  booktitle={Proceedings of the 19th ACM conference on computer-supported cooperative work \& social computing},
  pages={1376--1389},
  year={2016}
}

@inproceedings{cagiltay2023family,
  title={Family theories in child-robot interactions: understanding families as a whole for child-robot interaction design},
  author={Cagiltay, Bengisu and Mutlu, Bilge and Kerr, Margaret L},
  booktitle={Proceedings of the 22nd Annual ACM Interaction Design and Children Conference},
  pages={367--374},
  year={2023}
}

@inproceedings{sengers2006staying,
  title={Staying open to interpretation: engaging multiple meanings in design and evaluation},
  author={Sengers, Phoebe and Gaver, Bill},
  booktitle={Proceedings of the 6th conference on Designing Interactive systems},
  pages={99--108},
  year={2006}
}

@inproceedings{maclean1990user,
  title={User-tailorable systems: pressing the issues with buttons},
  author={MacLean, Allan and Carter, Kathleen and L{\"o}vstrand, Lennart and Moran, Thomas},
  booktitle={Proceedings of the SIGCHI conference on Human factors in computing systems},
  pages={175--182},
  year={1990}
}

@inproceedings{cagiltay2024toward,
  title={Toward family-robot interactions: A family-centered framework in hri},
  author={Cagiltay, Bengisu and Mutlu, Bilge},
  booktitle={Proceedings of the 2024 ACM/IEEE international conference on human-robot interaction},
  pages={76--85},
  year={2024}
}

@inproceedings{xu2024robots,
  title={Robots in family routines: Development of and initial insights from the family-robot routines inventory},
  author={Xu, Michael F and Cagiltay, Bengisu and Michaelis, Joseph and Sebo, Sarah and Mutlu, Bilge},
  booktitle={2024 33rd IEEE International Conference on Robot and Human Interactive Communication (ROMAN)},
  pages={1070--1077},
  year={2024},
  organization={IEEE}
}

@inproceedings{cagiltay2020investigating,
  title={Investigating family perceptions and design preferences for an in-home robot},
  author={Cagiltay, Bengisu and Ho, Hui-Ru and Michaelis, Joseph E and Mutlu, Bilge},
  booktitle={Proceedings of the interaction design and children conference},
  pages={229--242},
  year={2020}
}

@article{zhao2025robot,
  title={The robot that stayed: understanding how children and families engage with a retired social robot},
  author={Zhao, Zhao and McEwen, Rhonda},
  journal={Frontiers in Robotics and AI},
  volume={12},
  pages={1628089},
  year={2025},
  publisher={Frontiers Media SA}
}

@inproceedings{forlizzi2006service,
  title={Service robots in the domestic environment: a study of the roomba vacuum in the home},
  author={Forlizzi, Jodi and DiSalvo, Carl},
  booktitle={Proceedings of the 1st ACM SIGCHI/SIGART conference on Human-robot interaction},
  pages={258--265},
  year={2006}
}

@inproceedings{sun2026families,
  title={“Families are messy”: From Parent-Child Tensions to Family-Centered Design of Smart Home Technologies},
  author={Sun, Kaiwen and Xiaoyi Li, Jade and Chung, Irene and Radesky, Jenny and Yip, Jason and Brooks, Christopher and Schaub, Florian},
  booktitle={Proceedings of the 2026 CHI Conference on Human Factors in Computing Systems},
  pages={1--21},
  year={2026}
}

@article{hofstede2024human,
	title        = {Human-Robot Interaction: Enhancing co-design with responsible innovation},
	author       = {Hofstede, BM and Askari, S Ipakchian and Lukkien, DRM and Alberts, J and Nap, HH},
	year         = 2024,
	journal      = {Gerontechnology},
	publisher    = {International Society for Gerontechnology},
	volume       = 23,
	number       = 2,
	pages        = 6
}

@inproceedings{chen20253r,
	title        = {3R (Robots, Rooms, Relationships): Speculative Homes, Sentient Machines, and the Future of Domesticity},
	author       = {Chen, Lingyun and Xiao, Qing and Siteri, Matyas Istvan and Blevis, Eli},
	year         = 2025,
	booktitle    = {Proceedings of the 2025 Conference on Creativity and Cognition},
	pages        = {211--223}
}

@inproceedings{chen2026robots,
  title={Robots that evolve with us: Modular co-design for personalization, adaptability, and sustainability},
  author={Chen, Lingyun and Xiao, Qing and Zhang, Zitao and Blevis, Eli and {\v{S}}abanovi{\'c}, Selma},
  booktitle={Proceedings of the 2026 CHI Conference on Human Factors in Computing Systems},
  pages={1--24},
  year={2026}
}

@article{adams2008qualititative,
	title        = {A qualititative approach to HCI research},
	author       = {Adams, Anne and Lunt, Peter and Cairns, Paul},
	year         = 2008,
	publisher    = {Cambridge University Press}
}

@inproceedings{boehner2007hci,
	title        = {How HCI interprets the probes},
	author       = {Boehner, Kirsten and Vertesi, Janet and Sengers, Phoebe and Dourish, Paul},
	year         = 2007,
	booktitle    = {Proceedings of the SIGCHI conference on Human factors in computing systems},
	pages        = {1077--1086}
}

@incollection{clarke2014thematic,
	title        = {Thematic analysis},
	author       = {Clarke, Victoria and Braun, Virginia},
	year         = 2014,
	booktitle    = {Encyclopedia of critical psychology},
	publisher    = {Springer},
	pages        = {1947--1952}
}

@article{braun2006using,
  title={Using thematic analysis in psychology},
  author={Braun, Virginia and Clarke, Victoria},
  journal={Qualitative research in psychology},
  volume={3},
  number={2},
  pages={77--101},
  year={2006},
  publisher={Taylor \& Francis}
}

@article{crabtree2004domestic,
  title={Domestic Routines and Design for the Home.},
  author={Crabtree, Andy and Rodden, Tom},
  journal={Computer Supported Cooperative Work: The Journal of Collaborative Computing},
  volume={13},
  number={2},
  pages={191},
  year={2004}
}

@inproceedings{brush2011home,
  title={Home automation in the wild: challenges and opportunities},
  author={Brush, AJ Bernheim and Lee, Bongshin and Mahajan, Ratul and Agarwal, Sharad and Saroiu, Stefan and Dixon, Colin},
  booktitle={proceedings of the SIGCHI Conference on Human Factors in Computing Systems},
  pages={2115--2124},
  year={2011}
}

@inproceedings{geeng2019s,
  title={Who's in control? Interactions in multi-user smart homes},
  author={Geeng, Christine and Roesner, Franziska},
  booktitle={Proceedings of the 2019 CHI conference on human factors in computing systems},
  pages={1--13},
  year={2019}
}

@inproceedings{zeng2019understanding,
  title={Understanding and improving security and privacy in $\{$multi-user$\}$ smart homes: A design exploration and $\{$in-home$\}$ user study},
  author={Zeng, Eric and Roesner, Franziska},
  booktitle={28th USENIX Security Symposium (USENIX Security 19)},
  pages={159--176},
  year={2019}
}

@inproceedings{koshy2021we,
  title={“We just use what they give us”: Understanding passenger user perspectives in smart homes},
  author={Koshy, Vinay and Park, Joon Sung Sung and Cheng, Ti-Chung and Karahalios, Karrie},
  booktitle={Proceedings of the 2021 CHI Conference on Human Factors in Computing Systems},
  pages={1--14},
  year={2021}
}

@inproceedings{wozniak2023inhabiting,
  title={Inhabiting interconnected spaces: How users shape and appropriate their smart home ecosystems},
  author={Wo{\'z}niak, Miko{\l}aj P and V{\"o}ge, Sarah and Kr{\"u}ger, Ronja and M{\"u}ller, Heiko and Koelle, Marion and Boll, Susanne},
  booktitle={Proceedings of the 2023 CHI conference on human factors in computing systems},
  pages={1--18},
  year={2023}
}

@inproceedings{lee2024we,
  title={How we use together: coordinating individual preferences for using shared devices at home},
  author={Lee, Yoomi and Lim, Youn-kyung},
  booktitle={Proceedings of the 2024 ACM designing interactive systems conference},
  pages={3407--3418},
  year={2024}
}

@article{apthorpe2022you,
  title={You, me, and IoT: How internet-connected consumer devices affect interpersonal relationships},
  author={Apthorpe, Noah and Emami-Naeini, Pardis and Mathur, Arunesh and Chetty, Marshini and Feamster, Nick},
  journal={ACM Transactions on Internet of Things},
  volume={3},
  number={4},
  pages={1--29},
  year={2022},
  publisher={ACM New York, NY}
}

@article{sikder2022s,
  title={Who’s controlling my device? Multi-user multi-device-aware access control system for shared smart home environment},
  author={Sikder, Amit Kumar and Babun, Leonardo and Celik, Z Berkay and Aksu, Hidayet and McDaniel, Patrick and Kirda, Engin and Uluagac, A Selcuk},
  journal={ACM Transactions on Internet of Things},
  volume={3},
  number={4},
  pages={1--39},
  year={2022},
  publisher={ACM New York, NY}
}

@inproceedings{kanchi2021multi,
  title={A multi perspective access control in a smart home},
  author={Kanchi, Shravya and Karlapalem, Kamalakar},
  booktitle={Proceedings of the Eleventh ACM Conference on Data and Application Security and Privacy},
  pages={321--323},
  year={2021}
}

@article{meng2021owning,
  title={Owning and sharing: Privacy perceptions of smart speaker users},
  author={Meng, Nicole and Kek{\"u}ll{\"u}o{\u{g}}lu, Dilara and Vaniea, Kami},
  journal={Proceedings of the ACM on Human-Computer Interaction},
  volume={5},
  number={CSCW1},
  pages={1--29},
  year={2021},
  publisher={ACM New York, NY, USA}
}

@inproceedings{huang2020amazon,
  title={Amazon vs. my brother: How users of shared smart speakers perceive and cope with privacy risks},
  author={Huang, Yue and Obada-Obieh, Borke and Beznosov, Konstantin},
  booktitle={Proceedings of the 2020 CHI conference on human factors in computing systems},
  pages={1--13},
  year={2020}
}

@inproceedings{tabassum2020smart,
  title={Smart home beyond the home: A case for community-based access control},
  author={Tabassum, Madiha and Kropczynski, Jess and Wisniewski, Pamela and Lipford, Heather Richter},
  booktitle={Proceedings of the 2020 CHI Conference on Human Factors in Computing Systems},
  pages={1--12},
  year={2020}
}

@article{hughes2000patterns,
  title={Patterns of home life: informing design for domestic environments},
  author={Hughes, John and O'Brien, Jon and Rodden, Tom and Rouncefield, Mark and Viller, Stephen},
  journal={Personal technologies},
  volume={4},
  number={1},
  pages={25--38},
  year={2000},
  publisher={Springer}
}

@inproceedings{tolmie2002unremarkable,
  title={Unremarkable computing},
  author={Tolmie, Peter and Pycock, James and Diggins, Tim and MacLean, Allan and Karsenty, Alain},
  booktitle={Proceedings of the SIGCHI conference on Human factors in computing systems},
  pages={399--406},
  year={2002}
}

@inproceedings{brush2007yours,
  title={Yours, mine and ours? Sharing and use of technology in domestic environments},
  author={Brush, AJ Bernheim and Inkpen, Kori M},
  booktitle={International Conference on Ubiquitous Computing},
  pages={109--126},
  year={2007},
  organization={Springer}
}

@inproceedings{chetty2007smart,
  title={How smart homes learn: The evolution of the networked home and household},
  author={Chetty, Marshini and Sung, Ja-Young and Grinter, Rebecca E},
  booktitle={International Conference on Ubiquitous Computing},
  pages={127--144},
  year={2007},
  organization={Springer}
}

@inproceedings{mennicken2012hacking,
  title={Hacking the natural habitat: An in-the-wild study of smart homes, their development, and the people who live in them},
  author={Mennicken, Sarah and Huang, Elaine M},
  booktitle={International conference on pervasive computing},
  pages={143--160},
  year={2012},
  organization={Springer}
}

@inproceedings{bai2026towards,
  title={Towards considerate embodied ai: Co-designing situated multi-site healthcare robots from abstract concepts to high-fidelity prototypes},
  author={Bai, Yuanchen and Han, Ruixiang and Parikh, Niti and Ju, Wendy and Taylor, Angelique},
  booktitle={Proceedings of the 2026 CHI Conference on Human Factors in Computing Systems},
  pages={1--24},
  year={2026}
}

@article{sun2021child,
  title={Child safety in the smart home: parents' perceptions, needs, and mitigation strategies},
  author={Sun, Kaiwen and Zou, Yixin and Radesky, Jenny and Brooks, Christopher and Schaub, Florian},
  journal={Proceedings of the ACM on Human-Computer Interaction},
  volume={5},
  number={CSCW2},
  pages={1--41},
  year={2021},
  publisher={ACM New York, NY, USA}
}

@inproceedings{mazurek2010access,
  title={Access control for home data sharing: Attitudes, needs and practices},
  author={Mazurek, Michelle L and Arsenault, JP and Bresee, Joanna and Gupta, Nitin and Ion, Iulia and Johns, Christina and Lee, Daniel and Liang, Yuan and Olsen, Jenny and Salmon, Brandon and others},
  booktitle={Proceedings of the SIGCHI Conference on Human Factors in Computing Systems},
  pages={645--654},
  year={2010}
}

@inproceedings{davidoff2006principles,
  title={Principles of smart home control},
  author={Davidoff, Scott and Lee, Min Kyung and Yiu, Charles and Zimmerman, John and Dey, Anind K},
  booktitle={International conference on ubiquitous computing},
  pages={19--34},
  year={2006},
  organization={Springer}
}

@inproceedings{zaidi2026control,
  title={Control in Context: How Smart Home Users Navigate Proxy-based Schemes},
  author={Zaidi, Ali and Karanika, Anna and Cheng, Ti-Chung and Chiang, Yi-Shyuan and Cobb, Camille and Gupta, Indranil and Karahalios, Karrie},
  booktitle={Proceedings of the 2026 CHI Conference on Human Factors in Computing Systems},
  pages={1--18},
  year={2026}
}

@inproceedings{sung2007my,
  title={“My Roomba is Rambo”: intimate home appliances},
  author={Sung, Ja-Young and Guo, Lan and Grinter, Rebecca E and Christensen, Henrik I},
  booktitle={International conference on ubiquitous computing},
  pages={145--162},
  year={2007},
  organization={Springer}
}

@inproceedings{cagiltay2022understanding,
  title={Understanding factors that shape children’s long term engagement with an in-home learning companion robot},
  author={Cagiltay, Bengisu and White, Nathan Thomas and Ibtasar, Rabia and Mutlu, Bilge and Michaelis, Joseph},
  booktitle={Proceedings of the 21st annual ACM interaction design and children conference},
  pages={362--373},
  year={2022}
}

@inproceedings{ho2023designing,
  title={Designing parent-child-robot interactions to facilitate in-home parental math talk with young children},
  author={Ho, Hui-Ru and White, Nathan Thomas and Hubbard, Edward M and Mutlu, Bilge},
  booktitle={Proceedings of the 22nd Annual ACM Interaction Design and Children Conference},
  pages={355--366},
  year={2023}
}

@article{sanders2008cocreation,
  title={Co-creation and the new landscapes of design},
  author={Sanders, Elizabeth B.-N. and Stappers, Pieter Jan},
  journal={CoDesign},
  volume={4},
  number={1},
  pages={5--18},
  year={2008},
  publisher={Taylor \& Francis}
}

@inproceedings{ahtinen2023robocamp,
  title={Robocamp at home: Exploring families' co-learning with a social robot: Findings from a one-month study in the wild},
  author={Ahtinen, Aino and Beheshtian, Nasim and V{\"a}{\"a}n{\"a}nen, Kaisa},
  booktitle={Proceedings of the 2023 ACM/IEEE International Conference on Human-Robot Interaction},
  pages={331--340},
  year={2023}
}

@article{de2019robot,
  title={Robot navigation in domestic environments: Experiences using RGB-D sensors in real homes},
  author={De La Puente, Paloma and Bajones, Markus and Reuther, Christian and Wolf, Daniel and Fischinger, David and Vincze, Markus},
  journal={Journal of Intelligent \& Robotic Systems},
  volume={94},
  number={2},
  pages={455--470},
  year={2019},
  publisher={Springer}
}

@article{cocsar2020enrichme,
  title={ENRICHME: Perception and Interaction of an Assistive Robot for the Elderly at Home},
  author={Co{\c{s}}ar, Serhan and Fernandez-Carmona, Manuel and Agrigoroaie, Roxana and Pages, Jordi and Ferland, Fran{\c{c}}ois and Zhao, Feng and Yue, Shigang and Bellotto, Nicola and Tapus, Adriana},
  journal={International Journal of Social Robotics},
  volume={12},
  number={3},
  pages={779--805},
  year={2020},
  publisher={Springer}
}

@inproceedings{schneiders2021domestic,
  title={Domestic robots and the dream of automation: Understanding human interaction and intervention},
  author={Schneiders, Eike and Kanstrup, Anne Marie and Kjeldskov, Jesper and Skov, Mikael B},
  booktitle={Proceedings of the 2021 CHI Conference on Human Factors in Computing Systems},
  pages={1--13},
  year={2021}
}

@article{yim2007modular,
  title={Modular self-reconfigurable robot systems [grand challenges of robotics]},
  author={Yim, Mark and Shen, Wei-Min and Salemi, Behnam and Rus, Daniela and Moll, Mark and Lipson, Hod and Klavins, Eric and Chirikjian, Gregory S},
  journal={IEEE Robotics \& Automation Magazine},
  volume={14},
  number={1},
  pages={43--52},
  year={2007},
  publisher={IEEE}
}

@article{brunete2017current,
  title={Current trends in reconfigurable modular robots design},
  author={Brunete, Alberto and Ranganath, Avinash and Segovia, Sergio and De Frutos, Javier Perez and Hernando, Miguel and Gambao, Ernesto},
  journal={International Journal of Advanced Robotic Systems},
  volume={14},
  number={3},
  pages={1729881417710457},
  year={2017},
  publisher={SAGE Publications Sage UK: London, England}
}

@article{sprowitz2010roombots,
  title={Roombots: reconfigurable robots for adaptive furniture},
  author={Spr{\"o}witz, Alexander and Pouya, Soha and Bonardi, St{\'e}phane and Van Den Kieboom, Jesse and M{\"o}ckel, Rico and Billard, Aude and Dillenbourg, Pierre and Ijspeert, Auke Jan},
  journal={IEEE Computational Intelligence Magazine},
  volume={5},
  number={3},
  pages={20--32},
  year={2010},
  publisher={IEEE}
}

@inproceedings{chen2025sustainable,
  title={Sustainable robot future: A speculative design about humanity, robots, and ecology},
  author={Chen, Lingyun and Zhang, Zitao and Shan, Muwu and Xiao, Qing and Blevis, Eli},
  booktitle={Proceedings of the 2025 Conference on Creativity and Cognition},
  pages={902--915},
  year={2025}
}

@inproceedings{yokoi2026katakko,
  title={Katakko: Embodiment of Modular Robots through Automatic Motion Mapping},
  author={Yokoi, Sotaro and Shitanda, Naoki and Matsuo, Kento and Narumi, Takuji},
  booktitle={Proceedings of the Special Interest Group on Computer Graphics and Interactive Techniques Conference Emerging Technologies},
  pages={1--3},
  year={2026}
}

@inproceedings{strengers2019protection,
  title={Protection, productivity and pleasure in the smart home: Emerging expectations and gendered insights from Australian early adopters},
  author={Strengers, Yolande and Kennedy, Jenny and Arcari, Paula and Nicholls, Larissa and Gregg, Melissa},
  booktitle={Proceedings of the 2019 CHI conference on human factors in computing systems},
  pages={1--13},
  year={2019}
}

@inproceedings{chen2022designing,
  title={Designing long-term parent-child-robot triadic interaction at home through lived technology experiences and interviews},
  author={Chen, Huili and Ostrowski, Anastasia K and Jang, Soo Jung and Breazeal, Cynthia and Park, Hae Won},
  booktitle={2022 31st IEEE international conference on robot and human interactive communication (RO-MAN)},
  pages={401--408},
  year={2022},
  organization={IEEE}
}

@article{chen2025social,
  title={Social robots as conversational catalysts: Enhancing long-term human-human interaction at home},
  author={Chen, Huili and Kim, Yubin and Patterson, Kejia and Breazeal, Cynthia and Park, Hae Won},
  journal={Science Robotics},
  volume={10},
  number={100},
  pages={eadk3307},
  year={2025},
  publisher={American Association for the Advancement of Science}
}

@article{levinson2024our,
  title={Our business, not the robot’s: family conversations about privacy with social robots in the home},
  author={Levinson, Leigh and McKinney, Jessica and Nippert-Eng, Christena and Gomez, Randy and {\v{S}}abanovi{\'c}, Selma},
  journal={Frontiers in Robotics and AI},
  volume={11},
  pages={1331347},
  year={2024},
  publisher={Frontiers Media SA}
}

@article{levinson2026family,
  title={Family Privacy Perceptions of Robots in the Home: A Multi-Site Convergence across USA, Spain, and Ukraine},
  author={Levinson, Leigh and Garc{\'\i}a, Gonzalo A and Ivanchuk, Levko and P{\'e}rez, Guillermo and Alvarez Benito, Gloria and Amores, J Gabriel and Castro Malet, Manuel and Gomez, Randy and {\v{S}}abanovi{\'c}, Selma},
  journal={ACM Transactions on Human-Robot Interaction},
  volume={15},
  number={4},
  pages={1--39},
  year={2026},
  publisher={ACM New York, NY}
}

@article{dennler2023design,
  title={Design metaphors for understanding user expectations of socially interactive robot embodiments},
  author={Dennler, Nathaniel and Ruan, Changxiao and Hadiwijoyo, Jessica and Chen, Brenna and Nikolaidis, Stefanos and Matari{\'c}, Maja},
  journal={ACM Transactions on Human-Robot Interaction},
  volume={12},
  number={2},
  pages={1--41},
  year={2023},
  publisher={ACM New York, NY}
}

@article{tsui2025exploring,
  title={Exploring embodiment form factors of a home-helper robot: Perspectives from care receivers and caregivers},
  author={Tsui, Katherine M and Baggett, Rune and Chiang, Carol},
  journal={Applied Sciences},
  volume={15},
  number={2},
  pages={891},
  year={2025},
  publisher={MDPI}
}

@inproceedings{haripriyan2024human,
  title={Human-robot action teams: A behavioral analysis of team dynamics},
  author={Haripriyan, Arthi and Jamshad, Rabeya and Ramaraj, Preeti and Riek, Laurel D},
  booktitle={2024 33rd IEEE International conference on robot and human interactive communication (ROMAN)},
  pages={1443--1448},
  year={2024},
  organization={IEEE}
}

@inproceedings{michaelis2023off,
  title={" Off script:" Design opportunities emerging from long-term social robot interactions in-the-wild},
  author={Michaelis, Joseph E and Cagiltay, Bengisu and Ibtasar, Rabia and Mutlu, Bilge},
  booktitle={Proceedings of the 2023 ACM/IEEE International Conference on Human-Robot Interaction},
  pages={378--387},
  year={2023}
}

@article{seo2019modular,
  title={Modular reconfigurable robotics},
  author={Seo, Jungwon and Paik, Jamie and Yim, Mark},
  journal={Annual Review of Control, Robotics, and Autonomous Systems},
  volume={2},
  number={1},
  pages={63--88},
  year={2019},
  publisher={Annual Reviews}
}

@inproceedings{yim2000polybot,
  title={PolyBot: a modular reconfigurable robot},
  author={Yim, Mark and Duff, David G and Roufas, Kimon D},
  booktitle={Proceedings 2000 ICRA. millennium conference. IEEE international conference on robotics and automation. Symposia proceedings (Cat. No. 00CH37065)},
  volume={1},
  pages={514--520},
  year={2000},
  organization={IEEE}
}

@article{saab2019review,
  title={A review of coupling mechanism designs for modular reconfigurable robots},
  author={Saab, Wael and Racioppo, Peter and Ben-Tzvi, Pinhas},
  journal={Robotica},
  volume={37},
  number={2},
  pages={378--403},
  year={2019},
  publisher={Cambridge University Press}
}

@article{liang2025decoding,
  title={Decoding modular reconfigurable robots: A survey on mechanisms and design},
  author={Liang, Guanqi and Wu, Di and Tu, Yuxiao and Lam, Tin Lun},
  journal={The International Journal of Robotics Research},
  volume={44},
  number={5},
  pages={740--767},
  year={2025},
  publisher={Sage Publications Sage UK: London, England}
}

@article{ethiraj2004modularity,
  title={Modularity and innovation in complex systems},
  author={Ethiraj, Sendil K and Levinthal, Daniel},
  journal={Management science},
  volume={50},
  number={2},
  pages={159--173},
  year={2004},
  publisher={INFORMS}
}

@article{moubarak2012modular,
  title={Modular and reconfigurable mobile robotics},
  author={Moubarak, Paul and Ben-Tzvi, Pinhas},
  journal={Robotics and autonomous systems},
  volume={60},
  number={12},
  pages={1648--1663},
  year={2012},
  publisher={Elsevier}
}

@article{colle2025co,
  title={Co-design methodology for rapid prototyping of modular robots in care settings},
  author={Colle, Alexandre and Donaldson, Karen and Dragone, Mauro},
  journal={Frontiers in Robotics and AI},
  volume={12},
  pages={1581506},
  year={2025},
  publisher={Frontiers Media SA}
}

@article{antony2026introducing,
  title={Introducing M: A Modular, Modifiable Social Robot},
  author={Antony, Victor Nikhil and Gong, Zhili and Kim, Yoonjae and Huang, Chien-Ming},
  journal={arXiv preprint arXiv:2603.19134},
  year={2026}
}

@inproceedings{civit2024robots,
  title={Robots as Mediators to Resolve Multi-User Preference Conflicts},
  author={Civit, Aniol and Stower, Rebecca and Leite, Iolanda and Andriella, Antonio and Aleny{\`a}, Guillem},
  booktitle={2024 ALTRUIST Workshop on SociAL RoboTs for PeRsonalized, ContinUous and AdaptIve ASsisTance, BAILAR Workshop on Behavior Adaptation and Learning for Assistive Robotics, SCRITA Workshop on Trust, Acceptance and Social Cues in Human-Robot Interaction, and WARN Workshop on Weighing the Benefits of Autonomous Robot PersoNalisation, ALTRUIST-BAILAR-SCRITA-WARN 2024, Pasadena, United States of America, Aug 26 2024},
  year={2024},
  organization={CEUR-WS}
}

@article{joshi2025social,
  title={Social robot accessories for tailoring and appropriation of social robots},
  author={Joshi, Swapna and Kamino, Waki and {\v{S}}abanovi{\'c}, Selma},
  journal={International Journal of Social Robotics},
  volume={17},
  number={5},
  pages={917--936},
  year={2025},
  publisher={Springer}
}

@inproceedings{sproewitz2009roombots,
  title={Roombots-mechanical design of self-reconfiguring modular robots for adaptive furniture},
  author={Sproewitz, Alexander and Billard, Aude and Dillenbourg, Pierre and Ijspeert, Auke Jan},
  booktitle={2009 IEEE international conference on robotics and automation},
  pages={4259--4264},
  year={2009},
  organization={IEEE}
}

@article{dai2024research,
  title={Research on reconfiguration strategies for self-reconfiguring modular robots: a review},
  author={Dai, Ye and He, Shilong and Nie, XinLei and Rui, Xukun and Li, ShiKun and He, Sai},
  journal={Journal of Intelligent \& Robotic Systems},
  volume={110},
  number={2},
  pages={47},
  year={2024},
  publisher={Springer}
}

@article{bolotnikova2025optimized,
  title={Optimized user-guided motion control of modular robots},
  author={Bolotnikova, Anastasia and Holdcroft, Kevin and Cerbone, Henry and Belke, Christoph and Ijspeert, Auke and Paik, Jamie},
  journal={Nature communications},
  volume={16},
  number={1},
  pages={8675},
  year={2025},
  publisher={Nature Publishing Group UK London}
}

@article{hauser2020roombots,
  title={Roombots extended: Challenges in the next generation of self-reconfigurable modular robots and their application in adaptive and assistive furniture},
  author={Hauser, Simon and Mutlu, Mehmet and L{\'e}ziart, P-A and Khodr, Hala and Bernardino, Alexandre and Ijspeert, Auke Jan},
  journal={Robotics and Autonomous Systems},
  volume={127},
  pages={103467},
  year={2020},
  publisher={Elsevier}
}

@article{zhao2024snail,
  title={Snail-inspired robotic swarms: a hybrid connector drives collective adaptation in unstructured outdoor environments},
  author={Zhao, Da and Luo, Haobo and Tu, Yuxiao and Meng, Chongxi and Lam, Tin Lun},
  journal={Nature Communications},
  volume={15},
  number={1},
  pages={3647},
  year={2024},
  publisher={Nature Publishing Group UK London}
}

@inproceedings{kawaharazuka2023daily,
  title={Daily assistive modular robot design based on multi-objective black-box optimization},
  author={Kawaharazuka, Kento and Makabe, Tasuku and Okada, Kei and Inaba, Masayuki},
  booktitle={2023 IEEE/RSJ International Conference on Intelligent Robots and Systems (IROS)},
  pages={9970--9977},
  year={2023},
  organization={IEEE}
}

@article{sung2010domestic,
  title={Domestic robot ecology: An initial framework to unpack long-term acceptance of robots at home},
  author={Sung, JaYoung and Grinter, Rebecca E and Christensen, Henrik I},
  journal={International Journal of Social Robotics},
  volume={2},
  number={4},
  pages={417--429},
  year={2010},
  publisher={Springer}
}

@inproceedings{frampton2026domestic,
  title={The domestic operating system: an empirical investigation of digital technology and hidden work in the home},
  author={Frampton, Sarah Lucy and Gould, Sandy JJ and Cox, Anna L},
  booktitle={Proceedings of the 2026 CHI Conference on Human Factors in Computing Systems},
  pages={1--22},
  year={2026}
}

@inproceedings{bardzell2010feminist,
  title={Feminist HCI: taking stock and outlining an agenda for design},
  author={Bardzell, Shaowen},
  booktitle={Proceedings of the SIGCHI conference on human factors in computing systems},
  pages={1301--1310},
  year={2010}
}

@misc{googleVoiceMatch,
  author       = {{Google}},
  title        = {Set up and manage Voice Match for your home or devices},
  howpublished = {\url{https://support.google.com/googlehome/answer/7320960}},
  note         = {Accessed: 2026-09-07}
}

@misc{amazonAlexaPersonalization,
  author = {{Amazon}},
  title  = {Personalization APIs for Alexa Development},
  url    = {https://developer.amazon.com/en-US/alexa/alexa-skills-kit/get-deeper/personalization-api},
  note   = {Accessed: 2026-09-07}
}

@inproceedings{haake1993take,
  title={Take CoVer: Exploiting version support in cooperative systems},
  author={Haake, Anja and Haake, J{\"o}rg M},
  booktitle={Proceedings of the INTERACT'93 and CHI'93 Conference on Human Factors in Computing Systems},
  pages={406--413},
  year={1993}
}

@article{saqib2025bystander,
  title={Bystander privacy in smart homes: A systematic review of concerns and solutions},
  author={Saqib, Eimaan and He, Shijing and Choy, Junghyun and Abu-Salma, Ruba and Such, Jose and Bernd, Julia and Javed, Mobin},
  journal={ACM Transactions on Computer-Human Interaction},
  volume={32},
  number={5},
  pages={1--43},
  year={2025},
  publisher={ACM New York, NY}
}

@inproceedings{taylor2005artful,
  title={Artful systems in the home},
  author={Taylor, Alex S and Swan, Laurel},
  booktitle={Proceedings of the SIGCHI conference on Human factors in computing systems},
  pages={641--650},
  year={2005}
}

@inproceedings{fink2011people,
  title={People’s perception of domestic service robots: same household, same opinion?},
  author={Fink, Julia and Bauwens, Val{\'e}rie and Mubin, Omar and Kaplan, Fr{\'e}d{\'e}ric and Dillenbourg, Pierre},
  booktitle={International conference on social robotics},
  pages={204--213},
  year={2011},
  organization={Springer}
}

@article{li2026s,
  title={" It's like a pet... but my pet doesn't collect data about me": Multi-person Households' Privacy Design Preferences for Household Robots},
  author={Li, Jennica and Zhang, Shirley and Sullivan, Dakota and Cagiltay, Bengisu and Kirkorian, Heather and Mutlu, Bilge and Fawaz, Kassem},
  journal={arXiv preprint arXiv:2602.16975},
  year={2026}
}

@inproceedings{reig2020not,
  title={Not some random agent: Multi-person interaction with a personalizing service robot},
  author={Reig, Samantha and Luria, Michal and Wang, Janet Z and Oltman, Danielle and Carter, Elizabeth Jeanne and Steinfeld, Aaron and Forlizzi, Jodi and Zimmerman, John},
  booktitle={Proceedings of the 2020 ACM/IEEE international conference on human-robot interaction},
  pages={289--297},
  year={2020}
}

@inproceedings{lee2012personalization,
  title={Personalization in HRI: A longitudinal field experiment},
  author={Lee, Min Kyung and Forlizzi, Jodi and Kiesler, Sara and Rybski, Paul and Antanitis, John and Savetsila, Sarun},
  booktitle={Proceedings of the seventh annual ACM/IEEE international conference on Human-Robot Interaction},
  pages={319--326},
  year={2012}
}
